\documentclass[%
 aip,
 amsmath,amssymb,
reprint, 
onecolumn 
]{revtex4-1}

\usepackage{graphicx}
\usepackage{dcolumn}
\usepackage{bm}

\usepackage[utf8]{inputenc}
\usepackage[T1]{fontenc}
\usepackage{mathptmx}
\usepackage{etoolbox}
\usepackage{color}
\usepackage{bbold}
\usepackage{hyperref}
\usepackage{orcidlink} 

\def\ketm#1{  \left\vert  #1   \right\rangle   }

\def\mem#1#2#3{  \left\langle #1 \left\vert  #2 \right\vert #3 \right\rangle   }

\makeatletter
\def\@email#1#2{%
 \endgroup
 \patchcmd{\titleblock@produce}
  {\frontmatter@RRAPformat}
  {\frontmatter@RRAPformat{\produce@RRAP{*#1\href{mailto:#2}{#2}}}\frontmatter@RRAPformat}
  {}{}
}%
\makeatother
\begin{document}

\preprint{AIP/123-QED}

\title[Prospects of probing atomic parity violation with vector light beams]{Prospects of probing atomic parity violation with vector light beams}

\author{J.~Richter\,\orcidlink{0000-0002-6223-0384}}
\affiliation{Van Swinderen Institute for Particle Physics and Gravity, University of Groningen, Nijenborgh 3, 9747 AG Groningen, Netherlands}

\author{B.~Hoppe}
\affiliation{Physikalisch-Technische Bundesanstalt, Bundesallee 100, D-38116 Braunschweig, Germany}
\affiliation{Institut für Mathematische Physik, Technische Universität Braunschweig, Mendelssohnstrasse 3, D-38106 Braunschweig, Germany}%

\author{R.~P.~Schmidt\,\orcidlink{0000-0003-1243-073X}}
\affiliation{Physikalisch-Technische Bundesanstalt, Bundesallee 100, D-38116 Braunschweig, Germany}
\affiliation{Institut für Mathematische Physik, Technische Universität Braunschweig, Mendelssohnstrasse 3, D-38106 Braunschweig, Germany}%

\author{A.~A.~Peshkov\,\orcidlink{0000-0003-4181-7044}}
\affiliation{Physikalisch-Technische Bundesanstalt, Bundesallee 100, D-38116 Braunschweig, Germany}
\affiliation{Institut für Mathematische Physik, Technische Universität Braunschweig, Mendelssohnstrasse 3, D-38106 Braunschweig, Germany}%

\author{A.~Afanasev\,\orcidlink{0000-0003-0679-3307}}
\affiliation{Department of Physics, The George Washington University, Washington, DC 20052, USA}%

\author{D.~Budker\,\orcidlink{0000-0002-7356-4814}}
\affiliation{Helmholtz Institute Mainz, D-55099 Mainz, Germany}
\affiliation{GSI Helmholtzzentrum für Schwerionenforschung GmbH, D-64291 Darmstadt, Germany}
\affiliation{Johannes Gutenberg University Mainz, D-55128 Mainz, Germany}
\affiliation{Department of Physics, University of California at Berkeley, Berkeley, California 94720-7300, USA}%

\author{A.~Surzhykov\,\orcidlink{0000-0002-6441-0864}}
\affiliation{Physikalisch-Technische Bundesanstalt, Bundesallee 100, D-38116 Braunschweig, Germany}
\affiliation{Institut für Mathematische Physik, Technische Universität Braunschweig, Mendelssohnstrasse 3, D-38106 Braunschweig, Germany}
\affiliation{Laboratory for Emerging Nanometrology Braunschweig, Langer Kamp 6a/b, D-38106 Braunschweig, Germany}%

\date{\today}

\begin{abstract}
We present a theoretical study of the prospects for using structured light for atomic parity-violation (APV) spectroscopy. Our analysis focuses on atomic photoexcitation that can proceed via parity-conserving magnetic-dipole ($M1$) and weak-induced electric-dipole ($E1$) channels and is driven by a coherent superposition of radially and azimuthally polarized modes, forming an azimuthally-radially polarized beam (ARPB). We demonstrate that varying the relative phase and amplitude ratio of the two constituent modes of the ARPB allows the $E1$--$M1$ interference to be controlled and substantially enhanced relative to the parity-conserving $M1$ background. Such an enhancement is particularly pronounced for transitions between Zeeman sublevels with the same magnetic quantum number, for which the $E1$ and $M1$ excitation amplitudes are driven exclusively by the longitudinal electric and magnetic fields of the ARPB, respectively. To quantify the enhancement of the APV signal and assess the corresponding statistical sensitivity, we present detailed calculations for the $1s_{1/2} \to 2s_{1/2}$ photoexcitation of hydrogen-like atoms, taking into account $2s_{1/2}$-$2p_{1/2}$ weak-interaction-induced mixing.
\end{abstract}

\maketitle

\section{\label{sec: Introduction} Introduction}

Since its first experimental observation in the late 1970s, atomic parity violation (APV) has provided a unique window into the low-energy electroweak sector of the Standard Model~\cite{Barkov1979,RobertsReview}. In subsequent decades, measurements in various atomic species~\cite{Bucksbaum1981,Edwards1995,Emmons1983,BOUCHIAT1982,Wood1997,Antypas2019} have established APV as a promising tool for testing the Standard Model and constraining physics beyond it~\cite{Safronova2018,Ginges2026}. Among these, the landmark experiment in cesium~\cite{Wood1997} has provided one of the most stringent tests of electroweak theory at low energies, while subsequent measurements in ytterbium have demonstrated exceptionally large APV effects~\cite{TsigutkinPRL2009} and their variation along an isotopic chain~\cite{Antypas2019}. Today, APV remains an active area of research, with ongoing investigations involving trapped ions, such as Ra$^+$~\cite{Versolato2010} and Ba$^+$~\cite{Fortson1993,Craik2026}, highly charged ions~\cite{Zolotorev1997,Labzowsky2007,Richter2022,Viatkina2026}, muonic atoms~\cite{MuX,JPARC}, as well as related studies of parity violation in molecules~\cite{Berger2019}.

Among the various approaches to probing APV, spectroscopy of atomic transitions plays a remarkable role. Such an APV spectroscopy relies on the weak interaction between atomic electrons and the nucleus, which \textit{mixes} atomic states of opposite parity and thereby gives rise to small parity-violating contributions to electromagnetic transition amplitudes. The interference of these APV contributions with parity-conserving transition amplitudes produces spectroscopic signals that are linear in the parity-mixing amplitude, making them accessible to precision measurements \cite{FortsonPR1984,NanosAdP2024,RobertsReview,Safronova2018}. One prominent example here is the interference between parity-violating electric-dipole ($E1$) and parity-conserving magnetic-dipole ($M1$) transition amplitudes. A number of experimental and theoretical studies have explored this $E1$--$M1$ interference through parity-violating optical rotation and circular dichroism in atomic photoexcitation~\cite{Barkov1979,Emmons1983,Edwards1995,Zolotorev1997,Richter2022}. In both types of measurements, the relative strength of the APV signal is governed by the ratio of the weak-induced $E1$ and parity-conserving $M1$ transition amplitudes. This ratio depends not only on the details of the weak interaction and of atomic structure, but also on the coupling of atomic electrons with the incoming electromagnetic radiation. In the present work, therefore, we investigate how \textit{tailoring} the spatial structure of the incident light can modify this coupling and whether it can lead to an enhancement of the APV signal.

To study the potential of tailored light for APV spectroscopy, we focus on $E1$--$M1$ interference in atomic photoexcitation driven by vector light beams. Such beams have attracted considerable interest because their spatially varying intensity and polarization patterns offer additional degrees of freedom for shaping the interaction between light and atomic electrons~\cite{RubinszteinDunlopJO2017,Wang/AVSQS:2020}. Of particular interest here are radially and azimuthally polarized beams, which in addition to their characteristic polarization patterns possess \textit{longitudinal} electric and magnetic field components, respectively. For suitable atomic transitions, these fields offer a unique possibility of adjusting the relative contributions of the $E1$ and $M1$ excitation amplitudes. In order to exploit this feature, we consider a coherent superposition of these two modes, known as an azimuthally-radially polarized beam (ARPB), and demonstrate that varying their relative phase and amplitude ratio allows the $E1$--$M1$ interference to be controlled and significantly enhanced relative to the parity-conserving $M1$ background. While the proposed approach can be generalized to other atomic transitions involving leading $M1$ and weak-induced $E1$ channels, our present calculations are carried out for the testbed example of the $1s_{1/2}\to 2s_{1/2}$ photoexcitation of hydrogen-like atoms, where the final $2s_{1/2}$ state acquires a small APV admixture of the $2p_{1/2}$ state.

The article is organized as follows. In Sec.~\ref{sec:APV_spectroscopy}, we outline the theoretical background of APV spectroscopy and illustrate it for the $1s_{1/2} \to 2s_{1/2}$ excitation of hydrogen-like atoms by ``conventional'' plane-wave radiation, with a brief
discussion of fundamental Gaussian beams. In Sec.~\ref{sec:vector_light_beams}, we introduce radially and azimuthally polarized beams, together with their coherent superposition (ARPB), and discuss the spatial structure of their electric and magnetic fields. The corresponding $E1$ and $M1$ transition matrix elements are then derived in Sec.~\ref{sec:matrix_elements}. Based on these results, we evaluate in Sec.~\ref{sec:results} the $1s_{1/2}\to 2s_{1/2}$ photoexcitation rates, taking into account the weak-interaction-induced mixing of the $2s_{1/2}$ and $2p_{1/2}$ states. Two scenarios are considered: (i) photoexcitation of initially unpolarized atoms without resolving the final magnetic sublevels and (ii) transitions between Zeeman-resolved sublevels. For both scenarios, we analyze the APV interference signal and the associated statistical sensitivity. Our calculations demonstrate that ARPBs can substantially enhance the parity-violating $E1$--$M1$ interference contribution relative to the parity-conserving $M1$ background. Finally, we summarize our findings and provide a brief outlook in Sec.~\ref{sec:conclusion}.

\section{Atomic parity-violation spectroscopy}
\label{sec:APV_spectroscopy}

In this section, we briefly recall the basic concepts and expressions underlying conventional atomic parity-violation spectroscopy with plane-wave radiation. These results will serve as a reference for our subsequent investigations of APV effects induced by structured light. As a testbed system, we consider a hydrogen-like atom with zero nuclear spin, $I=0$, thus avoiding complications associated with hyperfine structure.

\subsection{Parity mixing of atomic levels}
\label{subsec:parity_mixing}

The nuclear-spin-independent part of the parity-violating weak interaction between the nucleus and a bound electron is described by the Hamiltonian
\begin{equation}
    \hat{H}_W = -\frac{G_F}{2\sqrt{2}}\, Q_W\, \gamma_5\, \rho_N(\bm{r}),
    \label{eq:H_W}
\end{equation}
where $G_F$ is the Fermi constant, $Q_W \approx -N + Z(1 - 4\sin^2\theta_W)$ is the nuclear weak charge, $\gamma_5$ is the Dirac matrix, $Z$ and $N$ are the proton and neutron numbers, respectively, and $\theta_W$ is the Weinberg angle~\cite{RobertsReview}. Moreover, $\rho_N(\bm{r})$ denotes the normalized nuclear density, $\int \rho_N(\bm{r})\,d^3r = 1$, and we assume equal spatial distributions of protons and neutrons.

The weak interaction $\hat{H}_W$ induces a small mixing of atomic states with opposite parity, which can be described by first-order perturbation theory. In a hydrogen-like system, for example, the $2s_{1/2}$ state acquires a small admixture of the nearly degenerate $2p_{1/2}$ state,
\begin{equation}
    \ketm{{2s}_{1/2}} \simeq \ketm{2s_{1/2}^{(0)}} 
    + i\,\eta_W \ketm{2p_{1/2}^{(0)}},
    \label{eq:mixed_state}
\end{equation}
with the mixing parameter
\begin{equation}
    i\eta_W = \frac{\mem{2p_{1/2}^{(0)}}{\hat{H}_W}{2s_{1/2}^{(0)}}}
                        {E_{2s}^{(0)} - E_{2p}^{(0)}}.
    \label{eq:mixing_param}
\end{equation}
Here, the superscript $(0)$ denotes atomic states obtained from the Dirac equation with the nuclear Coulomb potential and in the absence of the weak interaction. The corresponding energies include finite-nuclear-size and QED corrections, which lift the $2s_{1/2}$--$2p_{1/2}$ degeneracy. In Eq.~\eqref{eq:mixed_state}, we retain only the dominant $2p_{1/2}$ admixture and, for simplicity, neglect the natural widths of the $2s_{1/2}$ and $2p_{1/2}$ states in Eq.~\eqref{eq:mixing_param}. With the conventional choice of phases for the atomic states, the mixing coefficient $i\eta_W$ is purely imaginary, consistent with time-reversal (T) invariance~\cite{Khriplovich1990parity}.

\subsection{Photoexcitation rate}
\label{subsec:APV_rate_plane_wave}

\begin{figure}
    \centering
    \includegraphics[width=0.7\linewidth]{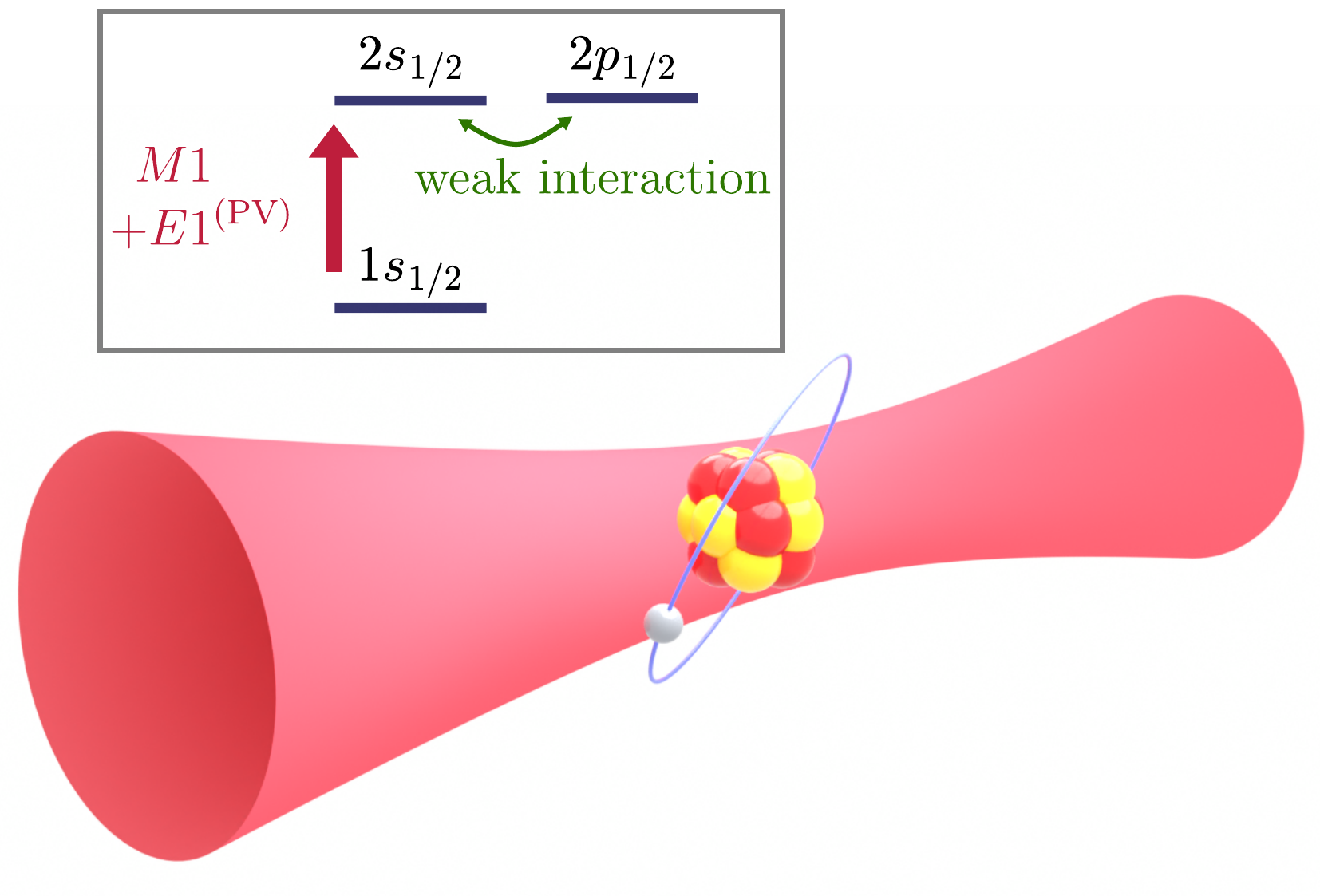}
    \caption{A simplified schematic of atomic parity-violation spectroscopy for a hydrogenic target. The weak interaction mixes the $2s_{1/2}$ and $2p_{1/2}$ states of opposite parity, giving rise to a parity-violating electric-dipole ($E1$) contribution to the leading magnetic-dipole ($M1$) $1s_{1/2}\to 2s_{1/2}$ transition.}
    \label{fig:APV schematic}
\end{figure}

In this section, we discuss how the weak-interaction-induced mixing of atomic states can be probed experimentally. Over the past decades, several methods have been proposed for this purpose, including measurements of optical rotation and parity-violating light shifts~\cite{Barkov1979,Edwards1995,Emmons1983,Fortson1993,Versolato2010,Craik2026}. Here, however, we focus on parity-violating effects on the photoexcitation rate. As a model system, we consider the $1s_{1/2} \to 2s_{1/2}$ excitation in hydrogen-like atoms, where the excited $2s_{1/2}$ state acquires a small admixture of the $2p_{1/2}$ state due to the weak interaction, as illustrated in Fig.~\ref{fig:APV schematic} and described by Eq.~\eqref{eq:mixed_state}.

To understand how the $2p_{1/2}$ admixture affects the photoexcitation process, we recall that in the absence of the weak interaction, the $1s_{1/2} \to 2s_{1/2}$ transition proceeds exclusively via the magnetic dipole ($M1$) channel. The $2s_{1/2}$--$2p_{1/2}$ mixing, however, allows an additional electric dipole ($E1$) contribution, which interferes with the leading $M1$ amplitude. This interference can be probed by comparing the photoexcitation rates for opposite circular polarizations of the incident light. In practice, laser beams have finite transverse profiles, often well approximated by the fundamental Gaussian mode. For a Gaussian beam of definite helicity, its electric and magnetic fields are locally proportional to each other, even beyond the paraxial approximation. Consequently, both the $M1$ excitation rate and the $E1$--$M1$ interference term have the same spatial dependence, leaving their ratio unchanged compared with the plane-wave case. This justifies the use of the plane-wave approximation for the theoretical description of the relative APV effect. In what follows, therefore, we consider the interaction of a target atom with plane-wave radiation before turning to structured vector light fields.

The photoexcitation rate of a target atom irradiated by circularly polarized plane-wave radiation with helicity $\lambda=\pm 1$ can be written as 
\begin{equation}
    \label{eq:APVrate_pw_theory}
    \Gamma(\lambda) = \Gamma^{(0)}_{M1} \left(1 + 2 \lambda \eta_W \frac{a_{E1}}{a_{M1}} \right) \, .
\end{equation}
By deriving this expression, we have neglected terms of order $\eta_W^2$, averaged over the initial atomic magnetic sublevels, and summed over the final ones. Here, moreover, $\Gamma^{(0)}_{M1}$ is the rate of the pure $M1$ transition, while $a_{M1}$ and $a_{E1}$ are the reduced matrix elements of the magnetic and electric dipole transitions, respectively.

The interference term in Eq.~\eqref{eq:APVrate_pw_theory} changes sign upon reversal of the photon helicity, $\lambda \to -\lambda$. As a result, the weak interaction leads to different $1s_{1/2} \to 2s_{1/2}$ excitation rates for left- and right-circularly polarized light. This effect, known as circular dichroism, can be quantified by the \textit{APV asymmetry parameter}
\begin{equation}
    \mathcal{R}
    = \frac{\Gamma(\lambda=+1) - \Gamma(\lambda=-1)}
           {\Gamma(\lambda=+1) + \Gamma(\lambda=-1)}
    = 2\eta_W \frac{a_{E1}}{a_{M1}} \, ,
    \label{eq:asym_pw}
\end{equation}
which is directly proportional to the weak mixing parameter $\eta_W$~\cite{Khriplovich1990parity,Zolotorev1997,Richter2022}. By measuring this asymmetry and using theoretical predictions for the $M1$ and $E1$ transition amplitudes, therefore, one can determine $\eta_W$ and, hence, obtain information about the nuclear weak charge $Q_W$.

For the subsequent analysis of atomic parity violation with structured light, it is instructive to express the polarization dependence of the $1s_{1/2} \to 2s_{1/2}$ excitation rate in the basis of linear polarizations. To this end, we consider a coherent superposition of two orthogonal linearly polarized components with equal amplitudes and a variable relative phase $\Phi$. For $\Phi=\pm\pi/2$, this superposition describes circularly polarized light with helicities $\lambda=\pm1$, while other values of $\Phi$ correspond to linear or elliptical polarization. For an arbitrary relative phase $\Phi$, the excitation rate can be written as
\begin{equation}
    \label{eq:Gamma_plane_wave_Phi}
    \Gamma(\Phi) = \Gamma^{(0)}_{M1} \left(1 + 2 \eta_W \frac{a_{E1}}{a_{M1}} \, \sin\Phi \right) = \Gamma^{(0)}_{M1}\left(1 + \mathcal{R}\,\sin\Phi\right) \, .
\end{equation}
This expression implies that the relative phase $\Phi$ controls the $E1$--$M1$ interference contribution, leading to a modulation of the excitation rate with an amplitude $|\mathcal{R}|$ relative to the parity-conserving $M1$ background. In the following, we investigate how specially tailored structured light modes can enhance the relative APV signal beyond its conventional plane-wave limit $\mathcal R$.

\subsection{Optical chirality and parity-violating photoexcitation}
\label{subsec:optical_chirality}

A more general description of the polarization dependence of the $E1$--$M1$ interference is provided by the optical chirality density, which is widely used to characterize the interaction of light with chiral molecules~\cite{Bliokh2011,Tang2010,Lipkin1964,Mackinnon2019,Pham2018}. For a monochromatic electromagnetic field, one can define the rescaled time-averaged optical chirality density as
\begin{equation}
    \chi(\bm{r}) = -\frac{1}{c}\,\mathrm{Im}
    \left[\bm{E}^{*}(\bm{r})\cdot\bm{B}(\bm{r})\right],
    \label{eq:chirality_def}
\end{equation}
where $\bm{E}(\bm{r})$ and $\bm{B}(\bm{r})$ denote the complex amplitudes of the electric and magnetic fields, respectively.

The sign of $\chi(\bm{r})$ characterizes the local handedness of the electromagnetic field, while its magnitude depends on both the field strengths and its chiral character. For plane-wave radiation, the normalized quantity $\chi/|\bm{B}|^2$ varies between $-1$ and $+1$, reaching the limiting values for opposite circular polarizations and vanishing for linear polarization. This allows us to rewrite the photoexcitation rate as
\begin{equation}
    \Gamma(\chi) = \Gamma^{(0)}_{M1}
    \left(1 + \mathcal{R} \,
    \frac{\chi}{|\bm{B}|^2}\right) \, ,
    \label{eq:R_chirality}
\end{equation}
thus establishing a direct connection between the optical chirality of the incident light and the relative strength of the parity-violating contribution to the photoexcitation rate.

For structured light, however, the electric and magnetic fields can have different spatial distributions. As a result, the ratio $\chi(\bm{r})/|\bm{B}(\bm{r})|^2$ can become position dependent and exceed the plane-wave range $[-1,+1]$. This opens the possibility of enhancing the relative APV contribution by suitably tailoring the spatial structure of the incident light.


\section{Vector light beams}
\label{sec:vector_light_beams}

In this section, we introduce the vector light beams relevant to our study of atomic parity violation. We first discuss Laguerre--Gaussian (LG) modes and show how they can be combined to construct radially and azimuthally polarized beams. We then consider coherent superpositions of these two modes, known as azimuthally--radially polarized beams (ARPBs) \cite{Herrero-Parareda2025}.

\subsection{Laguerre--Gaussian beams}
\label{subsec_LG_beams}

As ``building blocks'' for the vector light beams considered in this work, we employ Laguerre--Gaussian modes. Since LG solutions are well established, we just briefly recall their basic properties relevant to our study. Laguerre--Gaussian modes are characterized by the radial index $p$, frequency $\omega=ck$, beam waist $w_0$, helicity $\lambda$, and azimuthal index $m_l$~\cite{BarnettJO2016,AfanasevNewJPhys2018}. In the paraxial regime, $m_l$ corresponds to the projection of the orbital angular momentum (OAM) onto the beam axis. This axis is chosen to coincide with the quantization ($z$--) axis.

It is convenient to represent the vector potential of an LG beam as a coherent superposition of plane waves~\cite{PeshkovPRA2017,PeshkovPRA2023}. In the Coulomb gauge, this representation reads as
\begin{equation}
    \bm{A}^{(\mathrm{LG})}_{p \, m_l \, \lambda}(\bm{r})
    = A_0 \int a_{p \, m_l \, \lambda}(\bm{k}_\perp) \,\bm{e}_{\bm{k}\lambda}\,
    e^{i\bm{k}\cdot\bm{r}}\,
    \frac{d^2\bm{k}_\perp}{(2\pi)^2}\,,
    \label{eq:LG_beam_A}
\end{equation}
where $A_0$ is the field amplitude, $\bm{e}_{\bm{k}\lambda}$ is the polarization vector, and the amplitude $a_{p \, m_l \, \lambda}(\bm{k}_\perp)$ describes the angular spectrum of the beam. For the present study, LG modes with zero radial index $p=0$ and azimuthal index $m_l=-\lambda$ are of particular interest, since they are used to construct radially and azimuthally polarized beams. The angular spectrum of these modes is given by
\begin{equation}
    a_{0 \, -\lambda \,\lambda}(k_\perp) = -i\pi w_0^2
    \left(\frac{k_\perp w_0}{\sqrt{2}}\right)
    e^{-k_\perp^2w_0^2/4}\,,
    \label{eq:LG_spectrum}
\end{equation}
and is independent of the azimuthal angle of $\bm{k}_\perp$. As seen from this expression, moreover, both helicity components $\lambda = \pm 1$ share the same angular spectrum, which facilitates their coherent superposition into radially and azimuthally polarized beams, as discussed in the following subsection.

\subsection{Radially and azimuthally polarized beams}
\label{subsec:radially_azimuthally_polarized_beams}

The vector potentials for radially and azimuthally polarized beams can be constructed as linear combinations of two LG modes with opposite helicities $\lambda=\pm 1$ and azimuthal indices $m_l=\mp 1$,
\begin{subequations}
\begin{align}
    \bm{A}^{(\mathrm{rad})}({\bm r}) &=
    \frac{1}{\sqrt{2}}\left(
        \bm{A}^{(\mathrm{LG})}_{m_l=-1,\,\lambda=+1}({\bm r})
        + \bm{A}^{(\mathrm{LG})}_{m_l=+1,\,\lambda=-1}({\bm r})
    \right), \label{eq:A_rad_LG}\\
    \bm{A}^{(\mathrm{az})}({\bm r}) &=
    \frac{i}{\sqrt{2}}\left(
        \bm{A}^{(\mathrm{LG})}_{m_l=+1,\,\lambda=-1}({\bm r})
        - \bm{A}^{(\mathrm{LG})}_{m_l=-1,\,\lambda=+1}({\bm r})
    \right) \, , \label{eq:A_az_LG}
\end{align}
\label{eq:A_rad_az_LG}
\end{subequations}
where, for brevity, we have omitted the radial index $p=0$. For the present APV study, it is particularly important to examine not only the vector potentials of radially and azimuthally polarized beams but also the \textit{spatial structure} of their electric and magnetic fields, which drive the $E1$ and $M1$ transitions, respectively. Using the standard relations $\bm{E}=i\omega\bm{A}$ and $\bm{B}=\nabla\times\bm{A}$, the field structure in cylindrical coordinates $(r_\perp,\phi_r,z)$ reads as:
\begin{subequations}
\label{eq:field_structure_rad_az}
\begin{align}
    \bm{E}^{(\mathrm{rad})}({\bm r})
        &= E^{(\mathrm{rad})}_{r_\perp}(r_\perp) \, \bm{e}_{r_\perp}
         + E^{(\mathrm{rad})}_z (r_\perp) \, \bm{e}_z,
    &
    \bm{E}^{(\mathrm{az})}({\bm r})
        &= E^{(\mathrm{az})}_{\phi_r}(r_\perp) \, \bm{e}_{\phi_r},
    \\
    \bm{B}^{(\mathrm{rad})}({\bm r})
        &= B^{(\mathrm{rad})}_{\phi_r}(r_\perp) \, \bm{e}_{\phi_r},
    &
    \bm{B}^{(\mathrm{az})}({\bm r})
        &= B^{(\mathrm{az})}_{r_\perp}(r_\perp) \, \bm{e}_{r_\perp}
         + B^{(\mathrm{az})}_z(r_\perp) \, \bm{e}_z \, .
\end{align}
\end{subequations}
To obtain these expressions, we have employed the identity $\bm{k}\times\bm{e}_{\bm{k}\lambda}=-i\lambda k\bm{e}_{\bm{k}\lambda}$ and performed the integration over the azimuthal angle of the transverse momentum.

While the general expressions for the electric and magnetic field components appearing in Eq.~\eqref{eq:field_structure_rad_az} are presented and discussed in Appendix~\ref{app:electromagnetic_fields}, here we focus on the paraxial regime, $kw_0 \gg 1$, and restrict our consideration to the beam-waist plane, $z=0$. Under these conditions, which reflect the ``experimental'' geometry considered in our study, the field components can be written as:
\begin{subequations}
\label{eq:electric_magnetic_z0_approximate}
\begin{align}
    E^{(\mathrm{az})}_{\phi_r}(r_\perp)
    &= c B^{(\mathrm{rad})}_{\phi_r}(r_\perp)
     = i\omega A_0 \frac{\sqrt{2}r_\perp}{w_0}
       e^{-r_\perp^2/w_0^2}\,,
    \\[0.2cm]
    E^{(\mathrm{rad})}_{r_\perp}(r_\perp)
    &= -c B^{(\mathrm{az})}_{r_\perp}(r_\perp)
     \approx E^{(\mathrm{az})}_{\phi_r}(r_\perp)\,,
    \\[0.2cm]
    E^{(\mathrm{rad})}_z(r_\perp)
    &= -c B^{(\mathrm{az})}_z(r_\perp)
     = -c A_0 \frac{2\sqrt{2}}{w_0}
       \left(1-\frac{r_\perp^2}{w_0^2}\right)
       e^{-r_\perp^2/w_0^2}\,.
\end{align}
\end{subequations}
Here, the approximation $k_z= \sqrt{k^2-k_\perp^2}\approx k$ has been applied to the transverse radial field components, while the leading nonvanishing longitudinal contributions have been retained.

\begin{figure}
    \centering
    \includegraphics[width=0.65\linewidth]{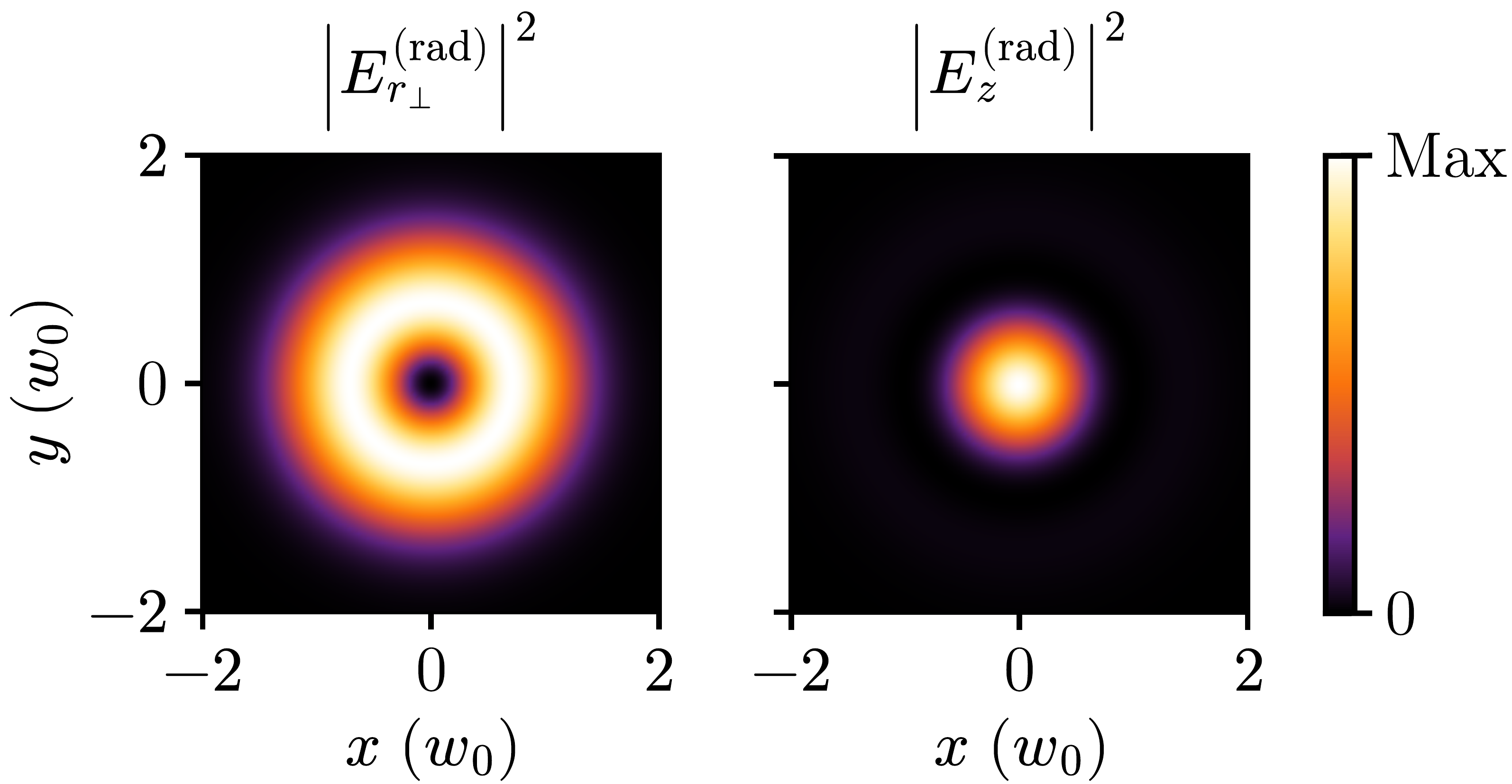}
    \caption{Spatial distributions of the squared magnitudes of the transverse radial electric-field component $E_{r_\perp}^{(\mathrm{rad})}$ (left) and the longitudinal component $E_z^{(\mathrm{rad})}$ (right) of the radially polarized beam. Both squared magnitudes are normalized to their respective maxima. The remaining electromagnetic field components can be obtained from Eqs.~\eqref{eq:electric_magnetic_z0_approximate}.}
    \label{fig:Vectorlight_components}
\end{figure}

The above analysis of the electromagnetic field geometry reveals several important properties of radially and azimuthally polarized beams. In particular, while the radially polarized beam possesses a longitudinal electric field component $E^{(\mathrm{rad})}_z$, the azimuthally polarized beam has a longitudinal magnetic field component $B^{(\mathrm{az})}_z$, both of which are generally nonzero away from the beam axis~\cite{QuinteiroPRA2017,SchmidtPRA2026}. Moreover, as follows from the general expressions given in Appendix~\ref{app:electromagnetic_fields}, \textit{all} transverse field components vanish on the beam axis, $r_\perp=0$, even beyond the paraxial approximation. This behavior is also evident from the paraxial expressions~\eqref{eq:electric_magnetic_z0_approximate}, which additionally suggest that the longitudinal field components $E^{(\mathrm{rad})}_z$ and $B^{(\mathrm{az})}_z$ reach their maximum values on the beam axis in the waist plane, as illustrated for the radially polarized beam in Fig.~\ref{fig:Vectorlight_components}. Consequently, at the beam center, a purely longitudinal electric field and a purely longitudinal magnetic field are produced by the radially and azimuthally polarized beams, respectively. 

\subsection{Superpositions of radially and azimuthally polarized beams}
\label{subsec:ARPB_beam}

\begin{figure}
    \centering
    \includegraphics[width=0.95\linewidth]{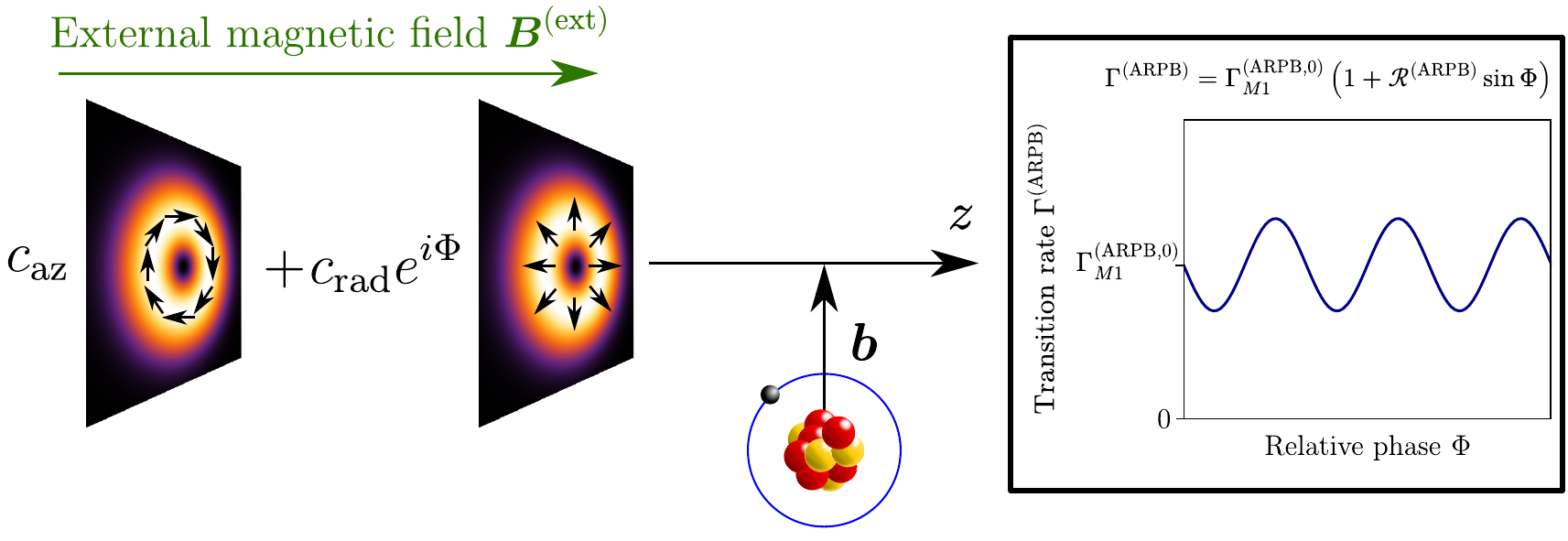}
    \caption{Schematic illustration of the proposed APV photoexcitation scheme. The incident light is described by a coherent superposition of radially and azimuthally polarized modes, forming an ARPB, as discussed in Sec.~\ref{subsec:ARPB_beam}. The target atom is located in the waist plane at a transverse distance $b$ from the beam axis, with an external magnetic field applied parallel to the beam propagation direction. Varying the relative phase $\Phi$ between the two ARPB modes produces a modulation of the photoexcitation rate due to the parity-violating $E1$--$M1$ interference. The amplitude of this modulation relative to the $M1$ background is characterized by the asymmetry parameter $\mathcal{R}^{\rm (ARPB)}$, as illustrated in the inset on the right.}
 \label{fig:APV_vectorlight_schematic}
\end{figure}

The presence of longitudinal electric and magnetic field components in radially and azimuthally polarized beams, respectively, offers a possibility to gain additional control over the parity-violating $E1$--$M1$ interference in atomic photoexcitation. To exploit this, we construct a coherent superposition of the two vector beams,
\begin{equation}
    \bm{A}^{(\mathrm{ARPB})}({\bm r})
    = c_{\mathrm{az}}\,\bm{A}^{(\mathrm{az})}({\bm r})
    + e^{i\Phi}\,c_{\mathrm{rad}}\,\bm{A}^{(\mathrm{rad})}({\bm r})\,,
    \label{eq:superposition_LG}
\end{equation}
which is sometimes referred to as an azimuthally--radially polarized beam~\cite{CapolinoAdvPhotonicsRes2024,Herrero-Parareda2025}. Here, the real, nonnegative coefficients $c_{\mathrm{az}}$ and $c_{\mathrm{rad}}$ satisfy $c_{\mathrm{az}}^2+c_{\mathrm{rad}}^2=1$, while $\Phi$ denotes the relative phase between the two beam components, see Fig.~\ref{fig:APV_vectorlight_schematic}.

While the vector potential~\eqref{eq:superposition_LG} will be used to calculate the atomic transition matrix elements, a qualitative understanding of the parity-violating effects also requires examining the electric and magnetic fields of the ARPB. Using the field components of the individual radially and azimuthally polarized beams, we obtain
\begin{subequations}
\label{eq:field_structure_ARPB}
\begin{align}
    \bm{E}^{(\mathrm{ARPB})}({\bm r})
    &= c_{\mathrm{rad}}\,e^{i\Phi}
       E^{(\mathrm{rad})}_{r_\perp}(r_{\perp})\,\bm{e}_{r_\perp}
     + c_{\mathrm{az}}
       E^{(\mathrm{az})}_{\phi_r}(r_{\perp})\,\bm{e}_{\phi_r}
     + c_{\mathrm{rad}}\,e^{i\Phi}
       E^{(\mathrm{rad})}_z(r_{\perp})\,\bm{e}_z\,,
    \\
    \bm{B}^{(\mathrm{ARPB})}({\bm r})
    &= c_{\mathrm{az}}
       B^{(\mathrm{az})}_{r_\perp}(r_{\perp})\,\bm{e}_{r_\perp}
     + c_{\mathrm{rad}}\,e^{i\Phi}
       B^{(\mathrm{rad})}_{\phi_r}(r_{\perp})\,\bm{e}_{\phi_r}
     + c_{\mathrm{az}}
       B^{(\mathrm{az})}_z(r_{\perp})\,\bm{e}_z\,.
\end{align}
\end{subequations}
Two conclusions can be drawn from these expressions. First, the \textit{transverse} electric and magnetic fields of the ARPB are, in general, elliptically polarized, and their ellipticity is controlled by the relative phase $\Phi$ and the ratio $c_{\mathrm{rad}}/c_{\mathrm{az}}$. Second, both $\bm{E}^{(\mathrm{ARPB})}$ and $\bm{B}^{(\mathrm{ARPB})}$ possess \textit{longitudinal} components, whose relative amplitudes depend on the ratio $c_{\mathrm{rad}}/c_{\mathrm{az}}$, while their relative phase can be varied through $\Phi$~\cite{CapolinoAdvPhotonicsRes2024,Herrero-Parareda2025,OtteNanophotonics2025}.

\section{Photoexcitation matrix elements}
\label{sec:matrix_elements}

The theoretical analysis of atomic photoexcitation can be traced back to the matrix element 
\begin{equation}
    \mathcal{M}^{(0)}_{\mu_f \mu_i}
    = \mem{n_f \kappa_f \mu_f}
      {\bm{\alpha}\cdot\bm{A}}
      {n_i \kappa_i \mu_i}\,,
    \label{eq:transition_matrix_element}
\end{equation}
that describes the transition $\ketm{n_i \kappa_i \mu_i} + \gamma \to \ketm{n_f \kappa_f \mu_f}$ between atomic states of \textit{definite parity}, with the superscript $(0)$ indicating that weak-interaction-induced mixing is for the moment neglected. Here, we work in the Coulomb gauge, and $\bm{\alpha}$ denotes the vector of Dirac matrices, while $n$, $\kappa$, and $\mu$ are the principal quantum number, Dirac angular quantum number, and total angular momentum projection, respectively~\cite{Johnson:2007,WenseEurPhysJA2020}. The evaluation of the transition matrix element~\eqref{eq:transition_matrix_element} requires knowledge of the vector potential $\bm{A}$ of the incident light field. In what follows, therefore, we first examine the matrix elements and their properties for radially and azimuthally polarized beams, and then turn to their coherent superpositions (ARPBs).

\subsection{E1 and M1 transition matrix elements for radially and azimuthally polarized beams}
\label{subsec:matrix_elements_vector_light}

In the present study, we evaluate the transition matrix elements for radially and azimuthally polarized beams within a fully relativistic framework and by using the multipole expansion of the vector potential. The details of these calculations are given in Appendix~\ref{app:matrix_elements}. Here, we focus on an important consequence of this analysis, namely that the $E1$ and $M1$ transition amplitudes can be expressed exactly in terms of the \textit{local} electric and magnetic fields, respectively. This representation provides a direct connection between $\mathcal{M}_{fi}$ and the electromagnetic field geometry, making the selection rules for transitions between magnetic sublevels particularly transparent. 

To analyze the properties of the $E1$ and $M1$ matrix elements and their relation to the local electromagnetic fields, let us first specify the geometry of our APV study. We consider transitions between hydrogenic states with $j_i = j_f = 1/2$ and choose the quantization axis along the beam axis ($z$--direction). The atom is assumed to be located in the beam waist plane, $z=0$, with the impact parameter $\bm{b} = (b\cos\phi_b, b\sin\phi_b, 0)$ being the transverse vector pointing from the atom towards the beam axis. For this configuration, the transition matrix elements can be written
\begin{subequations}
\label{eq:matrix_elements_az}
\begin{align}
    \mathcal{M}^{(\mathrm{az, 0})}_{\pm1/2,\pm1/2}(E1; {\bm b})
    &= 0\,,
    &\quad
    \mathcal{M}^{(\mathrm{az, 0})}_{\pm1/2,\pm1/2}(M1; {\bm b})
    &= \mp i\,\frac{\sqrt{\pi}}{\omega}\,
       a_{M1}\,cB^{(\mathrm{az})}_z(b)\,,
    \\[0.2cm]
    \mathcal{M}^{(\mathrm{az, 0})}_{\pm1/2,\mp1/2}(E1; {\bm b})
    &= \pm\frac{\sqrt{\pi}}{\omega}\,
       e^{\mp i\phi_b}\,
       a_{E1}\,E^{(\mathrm{az})}_{\phi_r}(b)\,,
    &\quad
    \mathcal{M}^{(\mathrm{az, 0})}_{\pm1/2,\mp1/2}(M1; {\bm b})
    &= i\,\frac{\sqrt{\pi}}{\omega}\,
       e^{\mp i\phi_b}\,
       a_{M1}\,cB^{(\mathrm{az})}_{r_\perp}(b)\,,
\end{align}
\end{subequations}
for azimuthally polarized light and
\begin{subequations}
\label{eq:matrix_elements_rad}
\begin{align}
    \mathcal{M}^{(\mathrm{rad, 0})}_{\pm1/2,\pm1/2}(E1; {\bm b})
    &= \mp i\,\frac{\sqrt{\pi}}{\omega}\,
       a_{E1}\,E^{(\mathrm{rad})}_z(b)\,,
    &\quad
    \mathcal{M}^{(\mathrm{rad, 0})}_{\pm1/2,\pm1/2}(M1; {\bm b})
    &= 0\,,
    \\[0.2cm]
    \mathcal{M}^{(\mathrm{rad, 0})}_{\pm1/2,\mp1/2}(E1; {\bm b})
    &= i\,\frac{\sqrt{\pi}}{\omega}\,
       e^{\mp i\phi_b}\,
       a_{E1}\,E^{(\mathrm{rad})}_{r_\perp}(b)\,,
    &\quad
    \mathcal{M}^{(\mathrm{rad, 0})}_{\pm1/2,\mp1/2}(M1; {\bm b})
    &= \pm\frac{\sqrt{\pi}}{\omega}\,
       e^{\mp i\phi_b}\,
       a_{M1}\,cB^{(\mathrm{rad})}_{\phi_r}(b)\, ,
\end{align}
\end{subequations}
for radially polarized light. In both cases, the first line corresponds to transitions without a change in the magnetic quantum number, $\Delta\mu=\mu_f-\mu_i=0$, while the second line describes transitions with $\Delta\mu=\pm1$.

Equations~\eqref{eq:matrix_elements_az} and \eqref{eq:matrix_elements_rad} reveal several important properties of the $E1$ and $M1$ transitions induced by vector light. First, only the \textit{longitudinal} field components contribute to dipole transitions with $\Delta\mu=0$. Therefore, since $B^{(\mathrm{rad})}_z=0$ and $E^{(\mathrm{az})}_z=0$, the radially and azimuthally polarized components drive exclusively the $E1$ and $M1$ ($\Delta\mu=0$) excitation channels, respectively. This selectivity holds at any transverse position $b$ within the beam. In contrast, transitions with $\Delta\mu=\pm1$ are driven by the transverse field components and can generally proceed through both $E1$ and $M1$ channels. 

Another important consequence of the field geometry emerges when the atom is located on the beam axis, $b=0$. As discussed in Sec.~\ref{subsec:radially_azimuthally_polarized_beams}, all \textit{transverse} electric and magnetic field components vanish at this location, even beyond the paraxial approximation. Consequently, both $E1$ and $M1$ transition amplitudes with $\Delta\mu=\pm1$ vanish, leaving only transitions with $\Delta\mu=0$. Again, these remaining transitions are exclusively of electric-dipole or magnetic-dipole character when induced by radially or azimuthally polarized light, respectively. 

\subsection{Transition matrix elements for azimuthally–-radially polarized beams}
\label{subsec:matrix_elements_ARPB}

Having discussed the transition matrix elements for radially and azimuthally polarized light, we now consider the amplitudes $\mathcal{M}^{(\mathrm{ARPB})}_{\mu_f\mu_i}$ for their coherent superposition~\eqref{eq:superposition_LG}. Since the matrix elements are linear in the vector potential, one can write
\begin{equation}
    \mathcal{M}^{(\mathrm{ARPB, 0})}_{\mu_f\mu_i}({\bm b})
    = c_{\mathrm{az}}\,\mathcal{M}^{(\mathrm{az, 0})}_{\mu_f\mu_i}({\bm b})
    + e^{i\Phi}\,c_{\mathrm{rad}}\,\mathcal{M}^{(\mathrm{rad}, 0)}_{\mu_f\mu_i}({\bm b})\,.
\end{equation}
By inserting Eqs.~\eqref{eq:matrix_elements_az} and \eqref{eq:matrix_elements_rad} into this expression and using the \textit{exact} electromagnetic duality relations $\bm{E}^{(\mathrm{rad})}=-c\bm{B}^{(\mathrm{az})}$ and $\bm{E}^{(\mathrm{az})}=c\bm{B}^{(\mathrm{rad})}$,
see Eq.~\eqref{eq:electric_magnetic_z0_approximate}, we obtain

\begin{subequations}
\label{eq:matrix_elements_ARPB}
\begin{align}
    \mathcal{M}^{(\mathrm{ARPB}, 0)}_{\pm1/2,\pm1/2}(E1; {\bm b})
    &= \mp i\,\frac{\sqrt{\pi}}{\omega}\,
       a_{E1}\,e^{i\Phi}c_{\mathrm{rad}}\,
       E^{(\mathrm{rad})}_z(b)\,,
    \\[0.2cm]
    \mathcal{M}^{(\mathrm{ARPB}, 0)}_{\pm1/2,\pm1/2}(M1; {\bm b})
    &= \pm i\,\frac{\sqrt{\pi}}{\omega}\,
       a_{M1}\,c_{\mathrm{az}}\,
       E^{(\mathrm{rad})}_z(b)\,,
    \\[0.2cm]
    \mathcal{M}^{(\mathrm{ARPB}, 0)}_{\pm1/2,\mp1/2}(E1; {\bm b})
    &= \frac{\sqrt{\pi}}{\omega}\,
       a_{E1}\,e^{\mp i\phi_b}
       \left[
           \pm c_{\mathrm{az}}E^{(\mathrm{az})}_{\phi_r}(b)
           +i e^{i\Phi}c_{\mathrm{rad}}E^{(\mathrm{rad})}_{r_\perp}(b)
       \right]\,,
    \\[0.2cm]
    \mathcal{M}^{(\mathrm{ARPB}, 0)}_{\pm1/2,\mp1/2}(M1; {\bm b})
    &= \frac{\sqrt{\pi}}{\omega}\,
       a_{M1}\,e^{\mp i\phi_b}
       \left[
           -i c_{\mathrm{az}}E^{(\mathrm{rad})}_{r_\perp}(b)
           \pm e^{i\Phi}c_{\mathrm{rad}}E^{(\mathrm{az})}_{\phi_r}(b)
       \right]\,.
\end{align}
\end{subequations}
The above expressions reveal an important difference between transitions with $\Delta\mu=0$ and $\Delta\mu=\pm1$. For $\Delta\mu=\pm1$, both radial and azimuthal beam components contribute to the $E1$ and $M1$ amplitudes, which involve two generally different transverse field profiles, $E_{r_\perp}^{(\mathrm{rad})}(b)$ and $E_{\phi_r}^{(\mathrm{az})}(b)$. In contrast, for $\Delta\mu=0$, the $E1$ and $M1$ amplitudes originate exclusively from the radially and azimuthally polarized components, respectively. Moreover, $\mathcal{M}^{(\mathrm{ARPB},0)}_{\Delta\mu=0}(E1; {\bm b})$ and $\mathcal{M}^{(\mathrm{ARPB},0)}_{\Delta\mu=0}(M1; {\bm b})$ have exactly the same spatial dependence, both being proportional to the longitudinal field component $E_z^{(\mathrm{rad})}(b)$. Their relative magnitude and phase can therefore be controlled by the coefficients $c_{\mathrm{rad}}$, $c_{\mathrm{az}}$, and the phase $\Phi$ of the ARPB. As we will discuss in the following section, this opens new opportunities for APV studies.

\section{Results: Parity--violating $1s_{1/2} \to 2s_{1/2}$ photoexcitation}
\label{sec:results}

In this section, we apply the formalism developed above to investigate the $1s_{1/2} \to 2s_{1/2}$ photoexcitation of hydrogen-like atoms by ARPBs. As discussed in Sec.~\ref{subsec:parity_mixing}, the excited $2s^{(0)}_{1/2}$ state acquires a small admixture of the $2p^{(0)}_{1/2}$ state due to the weak interaction. We first examine how this admixture modifies the transition matrix elements and then analyze its consequences for the photoexcitation rates.

Particular attention in our analysis will be paid to the effects of spatial delocalization of a target atom. To make the numerical results applicable to an \textit{arbitrary} hydrogen-like system, we express the transverse distances and spatial widths in units of the beam waist $w_0$ and fix the dimensionless focusing parameter $\pi w_0/\lambda_{\mathrm L}\approx 12.4$. The latter value is chosen close to the value $11.6$ reported in the recent experiment on the interaction of structured light with a trapped Ca$^+$ ion~\cite{SchmiegelowNatComm2016}. With this choice, the normalized $M1$ excitation rates, normalized APV asymmetries, and normalized figures of merit, presented below, are independent of the particular hydrogen-like system under consideration.

\subsection{Transition matrix elements for the parity-mixed $2s_{1/2}$ state}
\label{subsec:results_matrix_element}

The amplitude for the $1s_{1/2}\to 2s_{1/2}$ photoexcitation by an ARPB can be written as
\begin{equation}
    \mathcal{M}^{(\mathrm{ARPB})}_{\mu_f\mu_i}({\bm b})
    = \mathcal{M}^{(\mathrm{ARPB, 0})}_{\mu_f\mu_i}(M1; {\bm b})
    - i\eta_W\,
      \mathcal{M}^{(\mathrm{ARPB, 0})}_{\mu_f\mu_i}(E1; {\bm b})\,,
    \label{eq:APV_transition_amplitude}
\end{equation}
where the $M1$ and $E1$ matrix elements correspond to the unperturbed $1s_{1/2}\to 2s^{(0)}_{1/2}$ and $1s_{1/2}\to 2p^{(0)}_{1/2}$ transitions, respectively, and are given by Eq.~\eqref{eq:matrix_elements_ARPB}. Substituting these matrix elements and using the paraxial approximation~\eqref{eq:electric_magnetic_z0_approximate} for the transverse field components, we obtain
\begin{subequations}
\begin{align}
    \label{eq:matrix_elements_APV_Deltamu0}
    \mathcal{M}^{(\mathrm{ARPB})}_{\pm1/2,\pm1/2}(\bm{b})
    &= \pm\frac{\sqrt{\pi}}{\omega}\,
       E^{(\mathrm{rad})}_z(b)
       \left[
           i\,a_{M1}\,c_{\mathrm{az}}
           -\eta_W\,a_{E1}\,e^{i\Phi}c_{\mathrm{rad}}
       \right]\,,
    \\[0.2cm]
    \label{eq:matrix_elements_APV_Deltamu1}
    \mathcal{M}^{(\mathrm{ARPB})}_{\pm1/2,\mp1/2}(\bm{b})
    &\approx -\frac{\sqrt{\pi}}{\omega}\,
       e^{\mp i\phi_b}\,
       E^{(\mathrm{az})}_{\phi_r}(b)
       \left[
           i c_{\mathrm{az}}
           \mp e^{i\Phi}c_{\mathrm{rad}}
       \right]
       \left[
           a_{M1}\pm\eta_W a_{E1}
       \right]\,.
\end{align}
\end{subequations}
As seen from these expressions, the impact of the ARPB structure on parity-violating photoexcitation depends on the magnetic-sublevel transition under consideration. For $\Delta\mu=\pm1$, the transition amplitude~\eqref{eq:matrix_elements_APV_Deltamu1} factorizes into an atomic part, $a_{M1}\pm\eta_W a_{E1}$, and a factor describing the spatial and polarization structure of the ARPB. Consequently, the photoexcitation rate for each of $\Delta\mu=\pm1$ transitions retains the same dependence on the weak mixing as in the plane-wave case, Eq.~\eqref{eq:APVrate_pw_theory}, while all effects of the beam structure are absorbed into the $M1$ excitation rate. In contrast, for $\Delta\mu=0$, the amplitude~\eqref{eq:matrix_elements_APV_Deltamu0} cannot be factorized into individual atomic and beam-dependent factors. Hence, the magnitude and phase of the weak-induced $E1$ contribution with respect to the $M1$ amplitude can be controlled through the ARPB parameters $c_{\mathrm{az}}$, $c_{\mathrm{rad}}$, and $\Phi$.

\subsection{Photoexcitation of unpolarized atoms}
\label{subsec:results_unpolarized_atom}

\subsubsection{Localized atom}
\label{subsubsection_results_unpolarized_localized}

We now employ the transition amplitude~\eqref{eq:APV_transition_amplitude} to calculate the $1s_{1/2}\to 2s_{1/2}$ photoexcitation rate induced by an azimuthally-radially polarized beam. As a first scenario, the target atom is assumed to be initially unpolarized, while the magnetic sublevels $\mu_f$ of its (final) excited state remain unresolved. For this case and for an atom at a fixed transverse position $b$, the excitation rate
\begin{equation}
    \Gamma^{\rm (ARPB)}(b; \Phi) = \frac{\mathcal{N}}{2}\sum_{\mu_i,\mu_f} \left|\mathcal{M}^{(\mathrm{ARPB})}_{\mu_f\mu_i}({\bm b}) \right|^2= \Gamma_{M1}^{(\mathrm{ARPB},0)}(b)
    \left(1 + \mathcal{R}^{(\mathrm{ARPB})}(b)\,\sin\Phi\right) 
    \label{eq:Transition rate unresolved M}
\end{equation}
is obtained by averaging over the initial magnetic sublevels $\mu_i$ and summing over the final ones $\mu_f$. The prefactor $\mathcal{N}$ accounts for the electron--photon coupling and the spectral properties of the incident light, but cancels in all normalized quantities considered in the present work. In the expression (\ref{eq:Transition rate unresolved M}), moreover, the parity-conserving $M1$ excitation rate $\Gamma_{M1}^{(\mathrm{ARPB, 0})}(b)$ and the asymmetry parameter $\mathcal{R}^{(\mathrm{ARPB})}(b)$ follow from the \textit{exact} electromagnetic duality relations:
\begin{subequations}
\label{eq:APV_rate_parameters_ARB}
\begin{align}
    \Gamma_{M1}^{(\mathrm{ARPB, 0})}(b)
    &= \frac{{\mathcal N} \pi}{\omega^2}\, \left|a_{M1}\right|^2
    \left[
        c_{\mathrm{az}}^2
        \left|\bm{E}^{(\mathrm{rad})}({\bm b})\right|^2
        + c_{\mathrm{rad}}^2
        \left|\bm{E}^{(\mathrm{az})}({\bm b})\right|^2
    \right]\,,
    \label{eq:Gamma_M1_ARB}
    \\[0.2cm]
    \mathcal{R}^{(\mathrm{ARPB})}(b)
    &= -2\eta_W\frac{a_{E1}}{a_{M1}}\,
    \frac{
        c_{\mathrm{az}}c_{\mathrm{rad}}
        \left[
            \left|\bm{E}^{(\mathrm{rad})}({\bm b})\right|^2
            +\left|\bm{E}^{(\mathrm{az})}({\bm b})\right|^2
        \right]
    }{
        c_{\mathrm{az}}^2
        \left|\bm{E}^{(\mathrm{rad})}({\bm b})\right|^2
        +c_{\mathrm{rad}}^2
        \left|\bm{E}^{(\mathrm{az})}({\bm b})\right|^2
    }\, ,
    \label{eq:R_ARB}
\end{align}
\end{subequations}
with $|\bm{E}^{(\mathrm{rad})}({\bm b})|^2 = |E_{r_\perp}^{(\mathrm{rad})}(b)|^2 + |E_z^{(\mathrm{rad})}(b)|^2$ and $|\bm{E}^{(\mathrm{az})}({\bm b})|^2 = |E_{\phi_r}^{(\mathrm{az})}(b)|^2$ being the squared electric-field amplitudes of the individual radially and azimuthally polarized beams, respectively. Since the cylindrical components of the (electric and magnetic)  fields depend only on the transverse distance from the beam axis, both the excitation rate $\Gamma_{M1}^{(\mathrm{ARPB, 0})}(b)$ and the asymmetry parameter $\mathcal{R}^{(\mathrm{ARPB})}(b)$ depend solely on the magnitude $b=|{\bm b}|$ and are independent of the azimuthal position $\phi_b$ of the target atom.

Equation~\eqref{eq:Transition rate unresolved M} closely resembles the plane-wave result (\ref{eq:Gamma_plane_wave_Phi}), since in both cases the $E1$--$M1$ interference term can be controlled by varying the phase $\Phi$. In both cases, $\Phi$ describes the relative phase between two coherently superposed field components: (i) two orthogonal linear polarization components for plane-wave radiation and (ii) the radially and azimuthally polarized modes for an ARPB. Hence, for a plane wave, $\Phi$ controls the spatially uniform polarization state, while for an ARPB it determines the local polarization of the transverse electric field. For the longitudinal ARPB components, however, the situation is different since $\Phi$ now specifies the phase difference between the electric and magnetic fields, both directed along the beam axis. To describe the contributions of both transverse and longitudinal fields to the $E1$--$M1$ interference on equal footing, it is therefore useful to return to the optical chirality density $\chi$, introduced in Sec.~\ref{subsec:optical_chirality}.

To evaluate the optical chirality density of an azimuthally--radially polarized beam, we insert the field superposition~\eqref{eq:field_structure_ARPB} into its general definition~\eqref{eq:chirality_def} and employ once more the exact electromagnetic duality relations between the radially and azimuthally polarized components:
\begin{equation}
    \chi^{(\mathrm{ARPB})}(b; \Phi)
    = -\frac{1}{c}\,
    \mathrm{Im}\left[
        \bm{E}^{(\mathrm{ARPB})*}({\bm b}; \Phi)
        \cdot
        \bm{B}^{(\mathrm{ARPB})}({\bm b}; \Phi)
    \right]
    = -\frac{c_{\mathrm{az}}c_{\mathrm{rad}}}{c^2}
    \left[
        |\bm{E}^{(\mathrm{rad})}({\bm b})|^2
        +|\bm{E}^{(\mathrm{az})}({\bm b})|^2
    \right]\sin\Phi\,.
    \label{eq:chirality_density_ARB}
\end{equation}
Comparing this expression with Eq.~\eqref{eq:R_ARB}, we find that the $E1$--$M1$ interference term is directly proportional to the optical chirality density, as in the plane-wave case. Consequently, the APV correction to the $M1$ excitation rate can be written as:
\begin{equation}
    \mathcal{R}^{(\mathrm{ARPB})}(b)\sin\Phi
    = 2\eta_W\frac{a_{E1}}{a_{M1}}\,
    \frac{\chi^{(\mathrm{ARPB})}(b; \Phi)}
    {|\bm{B}^{(\mathrm{ARPB})}({\bm b}; \Phi)|^2}\, , 
    \label{eq:APV_chirality_ARB}
\end{equation}
where we used the identity $|\bm{B}^{(\mathrm{ARPB})}({\bm b},\Phi)|^2 = \left[ c_{\mathrm{az}}^2|\bm{E}^{(\mathrm{rad})}({\bm b})|^2 + c_{\mathrm{rad}}^2|\bm{E}^{(\mathrm{az})}({\bm b})|^2 \right]/c^2$. The appearance of the squared magnetic-field amplitude in the denominator has a direct physical interpretation, since $|\bm{B}^{(\mathrm{ARPB})}|^2$ is proportional to the parity-conserving $M1$ excitation rate. The numerator, in contrast, contains the optical chirality density, which characterizes the $E1$--$M1$ interference. It is worth mentioning, moreover, that $\chi^{(\mathrm{ARPB})}(b; \Phi)$ also includes contributions from the longitudinal electric and magnetic fields, whose phase relationship cannot be described in terms of transverse polarization.

We can see that the APV correction for an ARPB, Eq.~\eqref{eq:APV_chirality_ARB}, has the same form as for plane-wave radiation, cf. Eq.~\eqref{eq:R_chirality}. The essential difference, however, lies in the ratio $\chi/|\bm{B}|^2$. While its absolute value is bounded by unity for a plane wave, this limit may be exceeded for an ARPB, depending on the transverse position $b$ of the atom and the relative amplitudes of the radially and azimuthally polarized beam components. To explore this opportunity, we first consider two particular cases: equal beam amplitudes and an atom located on the beam axis.

For equal amplitudes of the radially and azimuthally polarized components, $c_{\mathrm{rad}}=c_{\mathrm{az}}$, the asymmetry parameter~\eqref{eq:R_ARB} simplifies to
\begin{equation}
    \mathcal{R}^{(\mathrm{ARPB})}(b; c_{\rm az} = c_{\rm rad})
    = -2\eta_W\frac{a_{E1}}{a_{M1}}
    = -\mathcal{R} \,,
    \label{eq:R_for_equal_weights}
\end{equation}
thus recovering the plane-wave result up to an overall sign arising from our convention for the relative phase $\Phi$. Although this result holds in general, it can be understood more intuitively within the paraxial approximation. In this limit, the transverse electric fields of the radially and azimuthally polarized components have approximately equal amplitudes, $E_{r_\perp}^{(\mathrm{rad})}(b)\approx E_{\phi_r}^{(\mathrm{az})}(b)$, see Eqs.~\eqref{eq:electric_magnetic_z0_approximate}. Their equal-weight superposition therefore produces locally the \textit{same} transverse polarization ellipticity as in the plane-wave case, independently of the atom's position $b$, wherever the transverse fields are nonzero. The longitudinal fields, which become particularly prominent near the beam axis, preserve this result by contributing to the optical chirality and the $M1$ excitation rate in the same proportion.

Besides the equal-amplitude scenario, another particularly interesting case concerns an atom located directly on the beam axis, $b=0$. As discussed above, \textit{all} transverse electric and magnetic field components vanish at this position, so that $1s_{1/2} \to 2s_{1/2}$ photoexcitation is driven exclusively by the longitudinal electric field of the radially polarized component and the longitudinal magnetic field of the azimuthally polarized component. The asymmetry parameter, obtained for this case,
\begin{equation}
    \mathcal{R}^{(\mathrm{ARPB})}(b = 0)
    = -2\eta_W\frac{a_{E1}}{a_{M1}}
      \frac{c_{\mathrm{rad}}}{c_{\mathrm{az}}}\,,
    \label{eq:Ratio_vector_beamaxis}
\end{equation}
is directly proportional to the amplitude ratio $c_{\mathrm{rad}}/c_{\mathrm{az}}$. This dependence follows immediately from the fact that for $b = 0$ the parity-conserving $M1$ and weak-induced $E1$ transition amplitudes are proportional to $c_{\mathrm{az}}$ and $c_{\mathrm{rad}}$, respectively. Increasing their ratio allows, therefore, the APV asymmetry to be enhanced relative to the $M1$ background. This enhancement can also be understood from the viewpoint of optical chirality. Indeed, although all transverse field components vanish on the beam axis, the longitudinal electric and magnetic fields can still produce nonzero optical chirality, $\chi^{(\mathrm{ARPB})}(b = 0; \Phi) = -(c_{\mathrm{az}}c_{\mathrm{rad}}/c^2)|E_z^{(\mathrm{rad})}(0)|^2\sin\Phi$, and, consequently, $E1$--$M1$ interference. In this case, the ratio $\chi/|\bm{B}|^2$ is directly proportional to $c_{\mathrm{rad}}/c_{\mathrm{az}}$ for a fixed phase $\Phi$.

\begin{figure}
    \centering
    \includegraphics[width=0.99\linewidth]{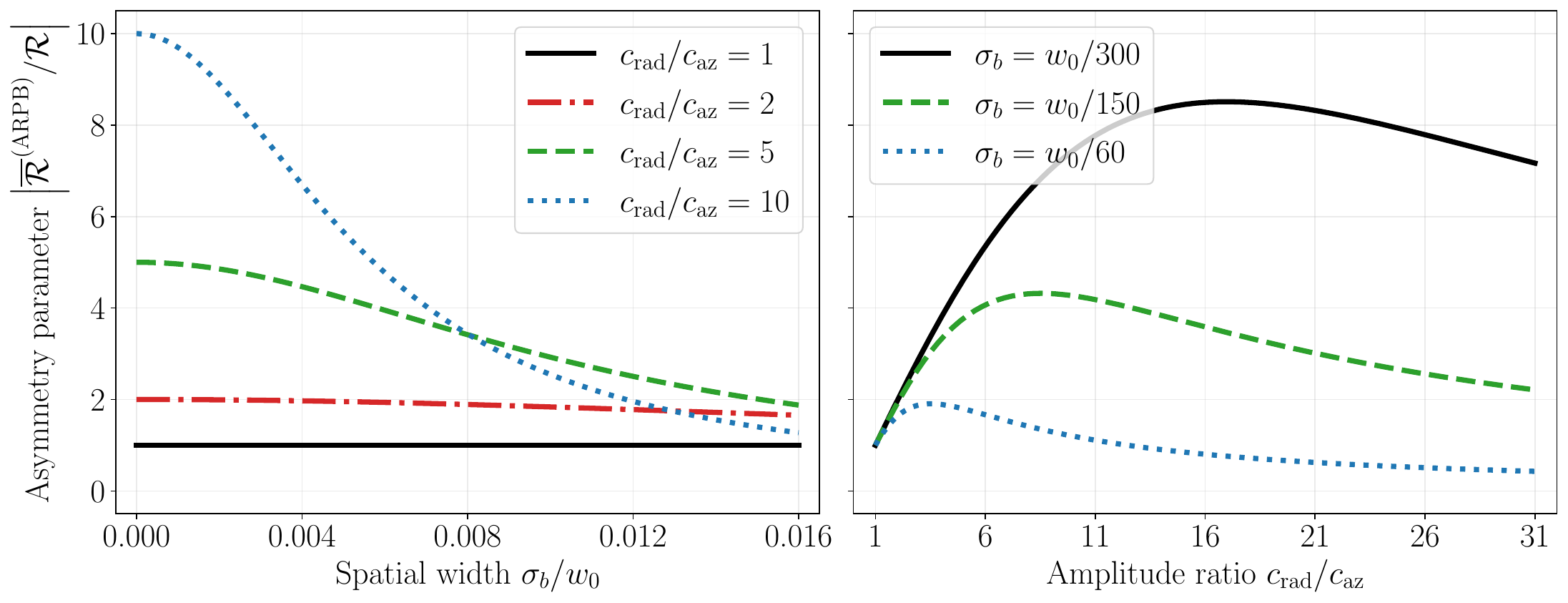}
    \caption{Absolute value of the spatially averaged APV asymmetry parameter $\overline{\mathcal{R}}^{(\mathrm{ARPB})}$, Eq.~\eqref{eq:Ratio_delocalized}, normalized to its plane-wave counterpart $\mathcal{R}$, Eq.~\eqref{eq:asym_pw}. Calculations are performed for the $1s_{1/2}\to 2s_{1/2}$ photoexcitation of an initially unpolarized hydrogen-like atom by an azimuthally--radially-polarized beam with a dimensionless focusing parameter $\pi w_0/\lambda_{\mathrm L}\approx 12.4$. The left panel shows the normalized asymmetry as a function of the transverse spatial width $\sigma_b/w_0$ for four amplitude ratios $c_{\mathrm{rad}}/c_{\mathrm{az}}=1$, $2$, $5$, and $10$. The right panel displays its dependence on $c_{\mathrm{rad}}/c_{\mathrm{az}}$ for three spatial widths $\sigma_b=w_0/300$, $w_0/150$, and $w_0/60$.} 
    \label{fig:APV_Ratio_unresolved_M}
\end{figure}
\subsubsection{Spatially delocalized atom}
\label{subsubsection_results_unpolarized_delocalized}

As discussed above, the use of an azimuthally--radially-polarized beam can significantly enhance the APV asymmetry in the $1s_{1/2} \to 2s_{1/2}$ photoexcitation, especially when the target atom is placed at the beam axis. To assess the practical potential of this scheme, however, we first need to consider a more realistic case of a spatially \textit{delocalized} atom, as typically encountered in atomic spectroscopy experiments. To account for the finite spatial extent of an atom, we describe its transverse position $\bm{b}$ by a normalized Gaussian probability distribution of width $\sigma_b$ centered on the beam axis,
\begin{equation}
    P(b) = \frac{1}{2\pi\sigma_b^2} \, \exp\left(-\frac{b^2}{2\sigma_b^2}\right) \, .
    \label{eq:Ion_distribution}
\end{equation}
The effective photoexcitation rate is then obtained by averaging its position-dependent counterpart over this distribution,
\begin{equation}
    \overline{\Gamma}^{(\mathrm{ARPB})}(\Phi)
    = \int {\rm d}^2{\bm b}\, P(b)\,
      \Gamma^{(\mathrm{ARPB})}(b; \Phi)
    = \overline{\Gamma}_{M1}^{(\mathrm{ARPB, 0})}
      \left[
      1+\overline{\mathcal{R}}^{(\mathrm{ARPB})}
      \sin\Phi
      \right].
    \label{eq:Transition_rate_delocalized}
\end{equation}
One can see that spatial averaging preserves the general form of Eq.~\eqref{eq:Transition rate unresolved M}, but modifies both the $M1$ rate and the APV asymmetry parameter, which now read 
\begin{subequations}\label{eq:Delocalized_parameters}
\begin{align}
    \overline{\Gamma}_{M1}^{(\mathrm{ARPB, 0})}
    &=
    \int {\rm d}^2{\bm b} \, P(b) \,
    \Gamma_{M1}^{(\mathrm{ARPB,0})}(b),
    \label{eq:Delocalized_M1}
    \\[4pt]
    \overline{\mathcal{R}}^{(\mathrm{ARPB})}
    &=
    \frac{
        \displaystyle\int {\rm d}^2{\bm b}\, P(b)\,
        \Gamma_{M1}^{(\mathrm{ARPB, 0})}(b)\,
        \mathcal{R}^{(\mathrm{ARPB})}(b)
    }{
        \overline{\Gamma}_{M1}^{(\mathrm{ARPB, 0})}
    }\,.
    \label{eq:Ratio_delocalized}
\end{align}
\end{subequations}
We note that Eqs.~\eqref{eq:Delocalized_parameters} can be obtained directly from Eqs.~\eqref{eq:APV_rate_parameters_ARB} by replacing the squared field magnitudes $|\bm{E}^{(\mathrm{rad})}({\bm b})|^2$ and $|\bm{E}^{(\mathrm{az})}({\bm b})|^2$ with their spatial averages over $P(b)$.

To investigate the effect of spatial delocalization on the APV asymmetry, we present in Fig.~\ref{fig:APV_Ratio_unresolved_M} the effective APV asymmetry \textit{normalized} to its plane-wave  counterpart~\eqref{eq:asym_pw}. Such a normalization eliminates the dependence on the atomic structure and weak-interaction parameters and thus allows us to isolate the effects of the beam geometry. The left panel of the figure displays the dependence of the ratio $|\overline{\mathcal{R}}^{(\mathrm{ARPB})}/\mathcal{R}|$ on the spatial width $\sigma_b$ for four amplitude ratios: $c_{\mathrm{rad}}/c_{\mathrm{az}} = 1$ (black solid line), $2$ (red dash--dotted line), $5$ (green dashed line), and $10$ (blue dotted line). For equal beam amplitudes, $c_{\mathrm{rad}} = c_{\mathrm{az}}$, the normalized asymmetry remains unity independent of $\sigma_b$, as expected from Eq.~\eqref{eq:R_for_equal_weights}. In contrast, for unequal beam amplitudes $\overline{\mathcal{R}}^{(\mathrm{ARPB})}$ exhibits a pronounced dependence on $\sigma_b$. For sufficiently narrow spatial distributions, in particular, the normalized asymmetry approaches its \textit{maximum} possible value, $c_{\mathrm{rad}}/c_{\mathrm{az}}$, as predicted by Eq.~\eqref{eq:Ratio_vector_beamaxis} for an atom located on the beam axis. With increasing $\sigma_b$, however, this enhancement is steadily reduced. Nevertheless, even for $\sigma_b \approx 0.015 w_0$, the normalized asymmetry remains larger than unity for both amplitude ratios $c_{\mathrm{rad}}/c_{\mathrm{az}}=5$ and $10$. Although spatial localization on the scale of a few percent of a beam waist has already been demonstrated in experiments with vortex light and single trapped ions~\cite{SchmiegelowNatComm2016,LangePRL2022}, achieving the degree of localization required for a substantial enhancement of the APV asymmetry may represent an experimental challenge.

\begin{figure}[t]
    \centering
    \includegraphics[width=0.99\linewidth]{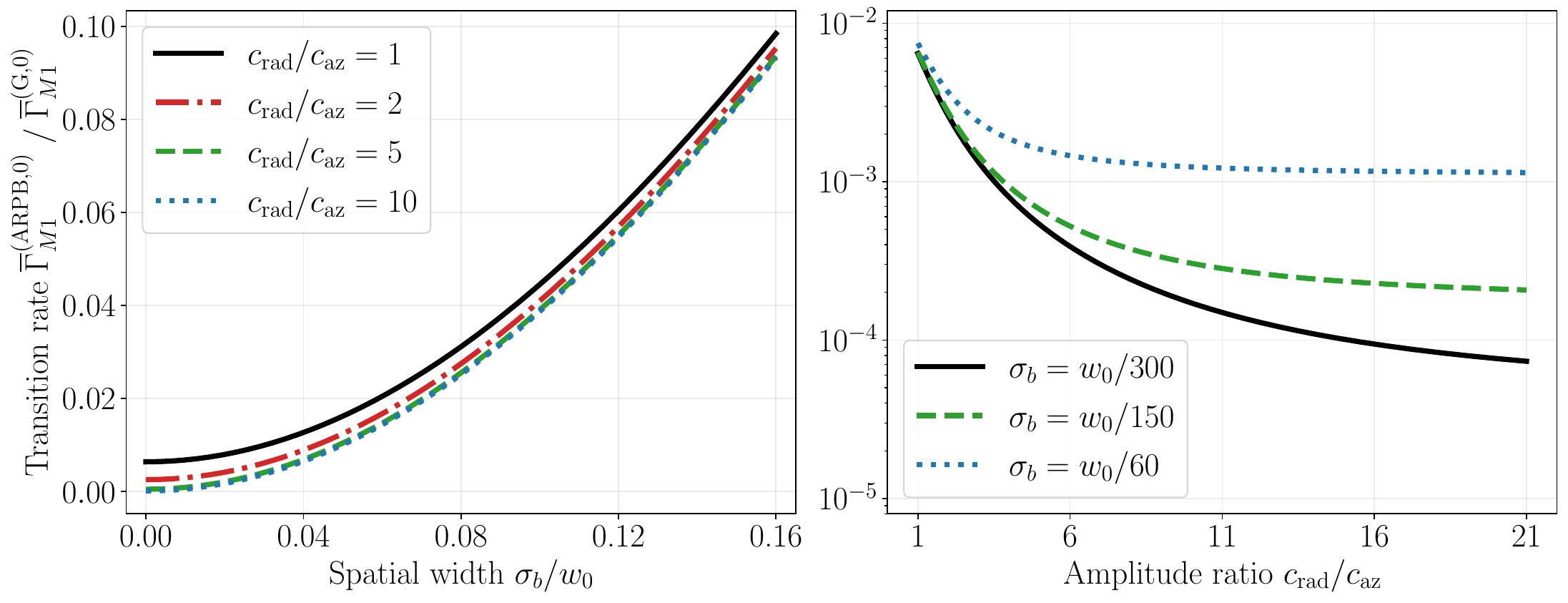}
    \caption{Spatially averaged $M1$ photoexcitation rate $\overline{\Gamma}_{M1}^{(\mathrm{ARPB},0)}$, Eq.~\eqref{eq:Delocalized_M1}, for an initially unpolarized hydrogen-like atom, normalized to the corresponding spatially averaged rate $\overline{\Gamma}_{M1}^{(\mathrm{G},0)}$ for a fundamental Gaussian beam at the same optical power. Both rates are averaged over the same Gaussian distribution of target positions. The left panel shows the normalized rate as a function of the spatial width $\sigma_b/w_0$ for four amplitude ratios $c_{\mathrm{rad}}/c_{\mathrm{az}}=1$, $2$, $5$, and $10$. The right panel displays its dependence on $c_{\mathrm{rad}}/c_{\mathrm{az}}$ for three spatial widths $\sigma_b=w_0/300$, $w_0/150$, and $w_0/60$. Calculations are performed for a dimensionless focusing parameter $\pi w_0/\lambda_{\mathrm L}\approx 12.4$.}
    \label{fig:GammaPlot_unpolarized_averaged}
\end{figure}

As one can see from the left panel of Fig.~\ref{fig:APV_Ratio_unresolved_M}, increasing the amplitude ratio $c_{\mathrm{rad}}/c_{\mathrm{az}}$ does not necessarily lead to a larger APV asymmetry for sufficiently large spatial widths $\sigma_b$. To investigate this effect in detail, we display in the right panel the parameter $|\overline{\mathcal{R}}^{(\mathrm{ARPB})}/\mathcal{R}|$ as a function of $c_{\mathrm{rad}}/c_{\mathrm{az}}$ for three spatial widths: $\sigma_b = w_0/300$ (black solid line), $w_0/150$ (green dashed line), and $w_0/60$ (blue dotted line). For all three widths $\sigma_b$,  the normalized asymmetry initially rises to a maximum before declining at larger amplitude ratios. Both the position and the magnitude of this maximum depend strongly on $\sigma_b$. For example, for $\sigma_b =w_0/300$, the APV asymmetry can be enhanced by almost an order of magnitude relative to the plane-wave case at $c_{\mathrm{rad}}/c_{\mathrm{az}}\approx 16$. In contrast, for the broad distribution, $\sigma_b = w_0/60$, the maximum enhancement is below 2 and occurs already at $c_{\mathrm{rad}}/c_{\mathrm{az}}\approx 3$. To understand this behavior, we return to the asymmetry parameter for a localized atom, Eq.~\eqref{eq:R_ARB}. While its numerator is proportional to $c_{\mathrm{az}}c_{\mathrm{rad}}$, the denominator contains contributions proportional to both $c_{\mathrm{az}}^2$ and $c_{\mathrm{rad}}^2$. The latter contribution vanishes for an atom placed at the beam axis, where $\bm{E}^{(\mathrm{az})}(0)=0$, leading to the linear dependence $\mathcal{R}^{(\mathrm{ARPB})}(b=0) \propto c_{\mathrm{rad}}/c_{\mathrm{az}}$. For a spatially delocalized atom, however, the term $c_{\mathrm{rad}}^2 \, \left|\bm{E}^{(\mathrm{az})}({\bm b})\right|^2$ gives a nonzero contribution after spatial averaging and becomes increasingly important as $c_{\mathrm{rad}}/c_{\mathrm{az}}$ grows. Eventually, it dominates the denominator, causing the effective APV asymmetry to decrease.

To conclude this subsection, we stress again that our proposed scheme for APV measurements relies on observation of the modulation of the photoexcitation rate upon varying the relative phase $\Phi$ between the radially and azimuthally polarized beam components. It should be noted, however, that even in the absence of the weak interaction, the excitation rates for \textit{individual} $\Delta\mu=\pm1$ transitions exhibit a $\sin\Phi$ dependence, as follows from Eq.~\eqref{eq:matrix_elements_APV_Deltamu1}. These parity-conserving modulations cancel, however, for an initially \textit{completely} unpolarized target if both transitions contribute with equal weights. Careful control of the initial atomic polarization as well as equal excitation and detection conditions for the two transitions $\Delta \mu = \pm 1$ are therefore important for avoiding spurious APV-like signals. Yet another very promising approach to avoid such parity-conserving modulations relies on selectively addressing $\Delta\mu=0$ transitions between Zeeman-resolved sublevels, as will be discussed in Sec.~\ref{subsec:results_Zeeman_sublevels}.

\subsubsection{Optimization of the APV signal}
\label{subsubsec:results_optomization}

The enhancement of the effective asymmetry parameter $\overline{\mathcal{R}}^{(\mathrm{ARPB})}$, discussed above, does not necessarily make parity violation easier to detect.  Indeed, as seen from Eq.~\eqref{eq:Transition_rate_delocalized}, the APV-dependent contribution to the $1s_{1/2} \to 2s_{1/2}$ photoexcitation rate is proportional to the product $\overline{\Gamma}_{M1}^{(\mathrm{ARPB,0})} \, \overline{\mathcal{R}}^{(\mathrm{ARPB})}$. A sufficiently large $M1$ excitation rate is therefore important for realistic parity-violation measurements with vector light. To assess how efficiently an ARPB drives the $M1$ transition, we calculate the averaged rate (\ref{eq:Delocalized_M1}) for different spatial widths $\sigma_b$ and amplitude ratios $c_{\mathrm{rad}}/c_{\mathrm{az}}$, as shown in Fig.~\ref{fig:GammaPlot_unpolarized_averaged}. For comparison, the results are normalized to $\overline{\Gamma}_{M1}^{(\mathrm{G},0)}$ for a fundamental Gaussian beam of the same total optical power and beam waist $w_0$, also evaluated for a delocalized target atom whose spatial distribution (\ref{eq:Ion_distribution}) is centered on the beam axis.

The left panel of Fig.~\ref{fig:GammaPlot_unpolarized_averaged} displays the ratio $\overline{\Gamma}_{M1}^{(\mathrm{ARPB,0})}/\overline{\Gamma}_{M1}^{(\mathrm{G},0)}$ as a function of the spatial width $\sigma_b$ for four amplitude ratios, $c_{\mathrm{rad}}/c_{\mathrm{az}}=1$, $2$, $5$, and $10$. As expected, the $M1$ excitation rate for an ARPB is smaller than that for the fundamental Gaussian mode. The strongest reduction of $\overline{\Gamma}_{M1}^{(\mathrm{ARPB,0})}$ is observed for an atom localized on the beam axis and for large amplitude ratios $c_{\mathrm{rad}}/c_{\mathrm{az}}$. However, the excitation rate increases considerably as the spatial width $\sigma_b$ grows and/or the amplitude ratio decreases. This behavior can be well understood from the spatial structure of the magnetic field of the ARPB. Indeed, while the $M1$ transition of an atom located on the beam axis is driven \textit{exclusively} by $B_z^{(\mathrm{az})}$, the transverse components $B_{r_\perp}^{(\mathrm{az})}$ and $B_{\phi_r}^{(\mathrm{rad})}$ can substantially contribute to the parity--conserving excitation of a spatially delocalized atom. Moreover, reduction of $c_{\mathrm{rad}}/c_{\mathrm{az}}$ leads to the growth of the relative weight of the azimuthally polarized component and hence strengthens the longitudinal magnetic field $B_z^{(\mathrm{az})}$. For the spatial widths considered, this also leads to higher $M1$ excitation rates, as also shown in the right panel of Fig.~\ref{fig:GammaPlot_unpolarized_averaged}.

\begin{figure}[t]
    \centering
    \includegraphics[width=0.45\linewidth]{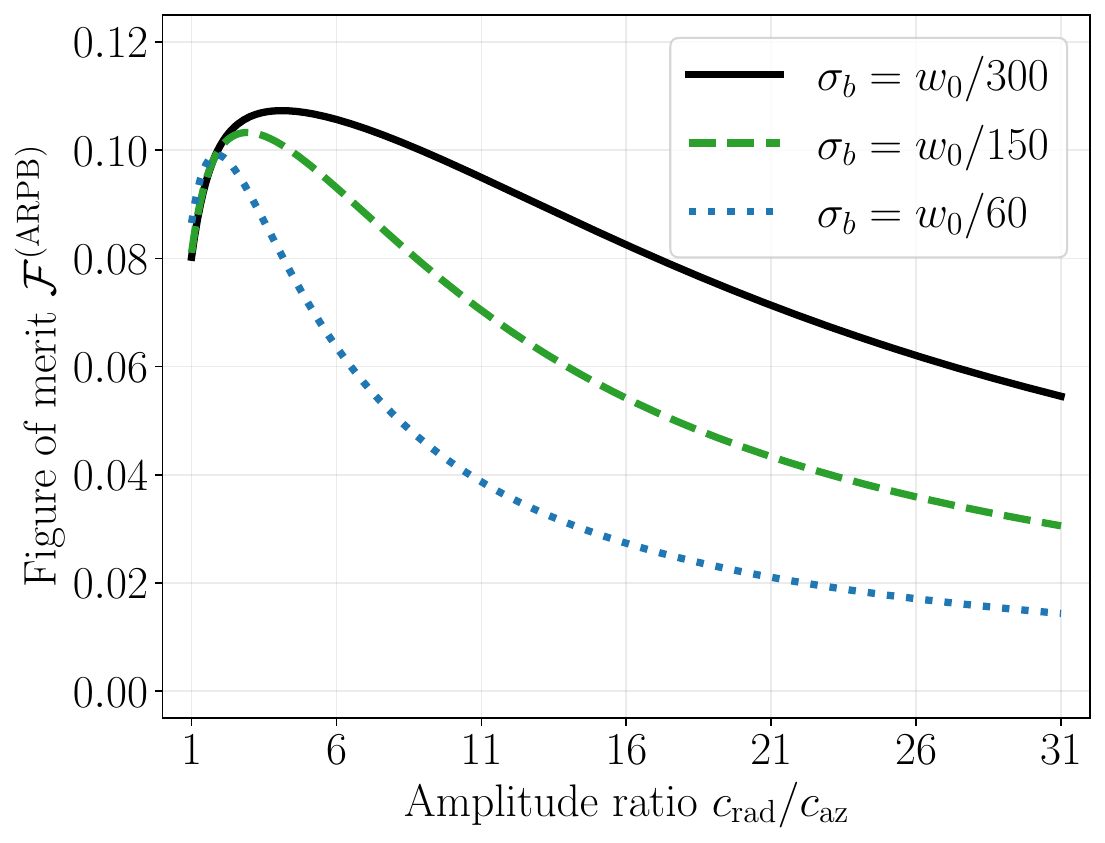}
    \caption{Shot-noise-limited figure of merit $\mathcal{F}^{(\mathrm{ARPB})}$, Eq.~\eqref{eq:FOM_def}, for the $1s_{1/2}\to 2s_{1/2}$ photoexcitation of an initially unpolarized hydrogen-like atom as a function of the amplitude ratio $c_{\mathrm{rad}}/c_{\mathrm{az}}$. The figure of merit characterizes the APV signal-to-noise ratio relative to that obtained with a fundamental Gaussian beam of the same optical power and for the same transverse distribution of target positions. Results are shown for three spatial widths $\sigma_b=w_0/300$, $w_0/150$, and $w_0/60$. Calculations are performed for a dimensionless focusing parameter $\pi w_0/\lambda_{\mathrm L}\approx 12.4$.}
    \label{fig:SignalToNoise}
\end{figure}

Having examined both the effective parameter $\overline{\mathcal{R}}^{(\mathrm{ARPB})}$ and the corresponding $M1$ excitation rate, we now turn to the foreseen statistical sensitivity of parity-violation measurements with ARPBs. Assuming shot-noise-limited detection, this sensitivity is determined by the magnitude of the APV asymmetry and the number of detected photoexcitation events. For a fixed measurement time and detection efficiency, the corresponding signal-to-noise ratio (SNR) is therefore proportional to the product of the parameter $\overline{\mathcal{R}}^{(\mathrm{ARPB})}$ and the square root of the $M1$ excitation rate. To compare different beam configurations without specifying particular experimental parameters, we introduce the figure of merit:
\begin{equation}
    \mathcal{F}^{(\mathrm{ARPB})}
    =
    \frac{
        |\overline{\mathcal{R}}^{(\mathrm{ARPB})}|
    }{
        |\mathcal{R}|
    }
    \sqrt{
        \frac{
            \overline{\Gamma}_{M1}^{(\mathrm{ARPB,0})}
        }{
            \overline{\Gamma}_{M1}^{(\mathrm{G},0)}
        }
    }\,,
    \label{eq:FOM_def}
\end{equation}
which is \textit{normalized} to its counterpart for a fundamental Gaussian beam of the same total optical power and interacting with the same spatial distribution of the target atom. In the denominator of this expression, moreover, we have implied $\overline{\mathcal{R}}^{(\mathrm{G})} = \mathcal{R}$, as justified by the plane-wave approximation for Gaussian beams discussed in Sec.~\ref{subsec:APV_rate_plane_wave}.

The normalized figure of merit $\mathcal{F}^{(\mathrm{ARPB})}$ is displayed in Fig.~\ref{fig:SignalToNoise} as a function of the amplitude ratio $c_{\mathrm{rad}}/c_{\mathrm{az}}$ for three different spatial widths $\sigma_b$. As seen from the figure, the statistical sensitivity initially grows with increasing amplitude ratio, reaches a maximum, and then decreases. Both the position and the magnitude of the maximum depend on $\sigma_b$, with more tightly localized atoms allowing for a more pronounced enhancement. Nevertheless, the normalized figure of merit remains below unity for the parameters considered, indicating that the enhancement of the APV asymmetry does not fully compensate for the reduction in the $M1$ excitation rate compared with the fundamental Gaussian beam.

\subsection{Photoexcitation of Zeeman-resolved sublevels}
\label{subsec:results_Zeeman_sublevels}

As discussed in the previous subsection, spatial delocalization of the unpolarized target atom can considerably reduce the APV asymmetry parameter $\overline{\mathcal{R}}^{(\mathrm{ARPB})}$. In what follows, we show that this limitation can be overcome by selectively addressing transitions between Zeeman-resolved sublevels with $\mu_i=\mu_f$. With the quantization axis defined by an \textit{external} magnetic field, taken along the beam propagation direction, see Fig.~\ref{fig:APV_vectorlight_schematic}, the $\Delta \mu = \mu_f - \mu_i  = 0$ transitions are driven \textit{exclusively} by the longitudinal magnetic $B_z^{(\mathrm{az})}$ and   electric $E_z^{(\mathrm{rad})}$ field components of the ARPB. To explore the consequences of this particular coupling, we start again with the case of a well--localized atom. The rate for the transition $\ketm{1s_{1/2} \mu_i} + \gamma \to \ketm{2s_{1/2} \mu_f = \mu_i}$ then reads as
\begin{equation}
    \Gamma^{(\mathrm{ARPB})}_{\Delta\mu=0}(b; \Phi) = \Gamma_{M1,\Delta\mu=0}^{(\mathrm{ARPB,0})}(b)
    \left[1 + \mathcal{R}^{(\mathrm{ARPB})}_{\Delta\mu=0} \sin\Phi \right],
    \label{eq:Transition rate resolved M}
\end{equation}
where the rate for parity--allowed $M1$ channel is given by
\begin{equation}
    \Gamma_{M1, \Delta\mu=0}^{(\mathrm{ARPB,0})}(b) =
    \frac{{\mathcal N} \pi c^2}{\omega^2}
    \left|a_{M1}\right|^2 c_{\mathrm{az}}^2
    \left|B_z^{(\mathrm{az})}(b)\right|^2 \, .
    \label{eq:Gamma_0 resolved M}
\end{equation}
As follows from this expression, $\Gamma_{M1,\Delta\mu=0}^{(\mathrm{ARPB,0})}(b)$ depends on the transverse position $b$ of the atom and approaches zero wherever $B_z^{(\mathrm{az})}(b) \to 0$. This is in contrast to the APV asymmetry parameter
\begin{equation}
    \mathcal{R}^{(\mathrm{ARPB})}_{\Delta\mu=0}
    =
    -2\eta_W\frac{a_{E1}}{a_{M1}}
    \frac{c_{\mathrm{rad}}}{c_{\mathrm{az}}}\, ,
    \label{eq:Ratio_vec_Zeeman}
\end{equation}
which is \textit{independent} of $b$ as follows from the fact that the longitudinal electric and magnetic field components have the same spatial dependence, see Eq.~(\ref{eq:electric_magnetic_z0_approximate}).

\begin{figure}[t]
    \centering
    \includegraphics[width=0.99\linewidth]{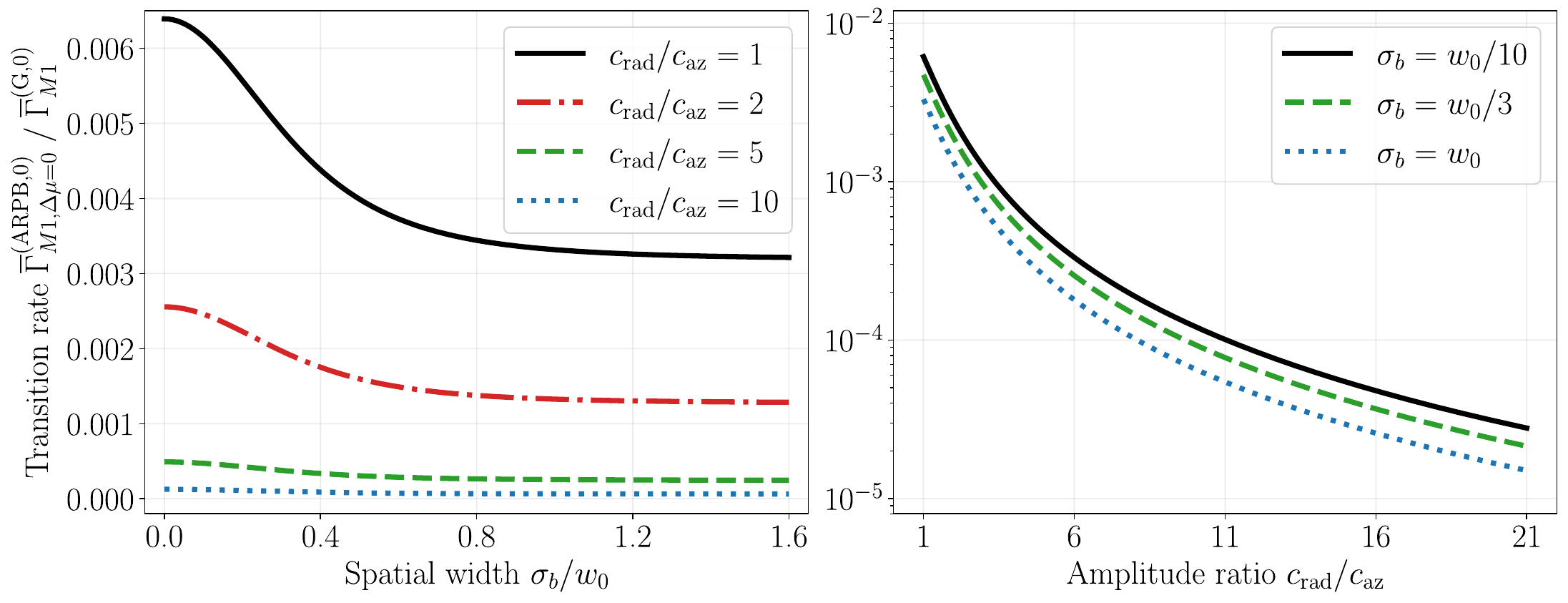}
    \caption{Same as Fig.~\ref{fig:GammaPlot_unpolarized_averaged}, but for the $1s_{1/2}\to 2s_{1/2}$ transition between Zeeman sublevels with the same magnetic quantum number, $\Delta\mu = \mu_f - \mu_i = 0$. In the right panel, results are shown for the spatial widths $\sigma_b=w_0/10$, $w_0/3$, and $w_0$.}
    \label{fig:GammaPlotDeltaMu0}
\end{figure}

The independence of the APV asymmetry parameter (\ref{eq:Ratio_vec_Zeeman}) from the atom's transverse position has an important implication for realistic photoexcitation experiments involving spatially delocalized atoms or even ensembles of atoms. Indeed, by averaging the photoexcitation rate \eqref{eq:Transition rate resolved M} over the Gaussian position distribution $P(\bm{b})$, we obtain:
\begin{equation}
    \overline{\Gamma}^{(\mathrm{ARPB})}_{\Delta\mu=0}(\Phi) =
    \overline{\Gamma}_{M1, \Delta\mu=0}^{(\mathrm{ARPB,0})} \, 
    \left[ 1+ \mathcal{R}^{(\mathrm{ARPB})}_{\Delta\mu=0} \sin\Phi \right],
\end{equation}
where $\overline{\Gamma}_{M1, \Delta\mu=0}^{(\mathrm{ARPB,0})} = \int {\rm d}^2\bm{b} \, P(b) \, \Gamma_{M1, \Delta\mu=0}^{(\mathrm{ARPB,0})}(b)$ while the APV asymmetry parameter remains unchanged and is given by Eq.~\eqref{eq:Ratio_vec_Zeeman}. Thus, in contrast to the case of unpolarized atoms, the parameter $\mathcal{R}^{(\mathrm{ARPB})}_{\Delta\mu=0}$ is not suppressed due to the spatial delocalization of the target. Its magnitude can instead be controlled by the amplitude ratio $c_{\mathrm{rad}}/c_{\mathrm{az}}$, on which it depends linearly, as follows from Eq.~\eqref{eq:Ratio_vec_Zeeman}. Moreover, the linear dependence of $\mathcal{R}^{(\mathrm{ARPB})}_{\Delta\mu=0}$ on $c_{\mathrm{rad}}/c_{\mathrm{az}}$ provides a new interesting opportunity of determining the plane-wave APV asymmetry parameter $\mathcal{R}$ and, hence, the weak-interaction mixing coefficient $\eta_W$. Namely, by measuring $\mathcal{R}^{(\mathrm{ARPB})}_{\Delta\mu=0}$ at several amplitude ratios, one can extract $\mathcal{R}$ from the slope of a linear fit.

Although the APV asymmetry parameter for $\Delta\mu=0$ transitions is insensitive to the delocalization of a target atom, the corresponding $M1$ excitation rate and statistical sensitivity are not. It is therefore instructive to examine how $\overline{\Gamma}_{M1,\Delta\mu=0}^{(\mathrm{ARPB},0)}$ depends on $\sigma_b$ and the amplitude ratio $c_{\mathrm{rad}}/c_{\mathrm{az}}$. The corresponding results, normalized again to the average rate $\overline{\Gamma}_{M1}^{(\mathrm{G},0)}$ for the fundamental Gaussian beam and unresolved magnetic substates, are displayed in Fig.~\ref{fig:GammaPlotDeltaMu0}. The left panel presents the normalized $M1$ rate as a function of $\sigma_b$ for four amplitude ratios, $c_{\mathrm{rad}}/c_{\mathrm{az}}=1$, $2$, $5$, and $10$. As seen from the figure, the ratio $\overline{\Gamma}_{M1,\Delta\mu=0}^{(\mathrm{ARPB,0})}/\overline{\Gamma}_{M1}^{(\mathrm{G},0)}$ remains below unity for all parameters considered. This is due to the fact that the selected $\Delta\mu=0$ transition is driven exclusively by the longitudinal magnetic field $B^{(\mathrm{az})}_z$, whereas the Gaussian reference includes contributions from both transverse ($\Delta\mu=\pm1$) and longitudinal ($\Delta\mu=0$) magnetic field components. Moreover, the different spatial profiles of $B_z^{(\mathrm{az})}$ and (predominantly transverse) magnetic field $\bm{B}^{(\mathrm{G})}$ of the Gaussian mode explain why the normalized rate decreases with increasing $\sigma_b$. Indeed, while $B_z^{(\mathrm{az})}(b) \sim (1-b^2/w_0^2)e^{-b^2/w_0^2}$, the dominant transverse magnetic field of the Gaussian mode is $|\bm{B}_\perp^{(\mathrm{G})}({\bm b})| \sim e^{-b^2/w_0^2}$. The additional radial dependence of $B_z^{(\mathrm{az})}$ leads to a stronger reduction of the ARPB excitation rate upon spatial averaging.

The right panel of Fig.~\ref{fig:GammaPlotDeltaMu0} displays the normalized $M1$ rate as a function of $c_{\mathrm{rad}}/c_{\mathrm{az}}$ for three different spatial widths $\sigma_b$.  For each width, the rate decreases monotonically as the amplitude ratio grows. This behavior follows directly from Eq.~\eqref{eq:Gamma_0 resolved M}, since the $M1$ excitation is driven exclusively by the azimuthally polarized component and hence scales as $c_{\mathrm{az}}^2=1/[1+(c_{\mathrm{rad}}/c_{\mathrm{az}})^2]$. This decrease is more pronounced than for the case of unpolarized atoms, where the transverse magnetic field of the radially polarized component provides an additional contribution proportional to $c_{\mathrm{rad}}^2$.

We are ready now to examine the statistical sensitivity of APV spectroscopy based on the excitation of Zeeman-resolved sublevels by azimuthally-radially polarized beams. Following the approach introduced in the previous subsection, we characterize it by the normalized figure of merit
\begin{equation}
\mathcal{F}^{(\mathrm{ARPB})}_{\Delta\mu=0}
=
\frac{|\mathcal{R}^{(\mathrm{ARPB})}_{\Delta\mu=0}|}
{|\mathcal{R}|}
\sqrt{
\frac{\overline{\Gamma}_{M1, \Delta\mu=0}^{(\mathrm{ARPB,0})}}
{\overline{\Gamma}_{M1}^{(\mathrm{G},0)}}
} \, .
\label{eq:normalized_FOM_Mu0}
\end{equation}
Here, the reference corresponds again to the excitation of unpolarized atoms by the fundamental Gaussian beam at the same optical power and for the same spatial distribution of the target.

\begin{figure}[t]
    \centering
    \includegraphics[width=0.45\linewidth]{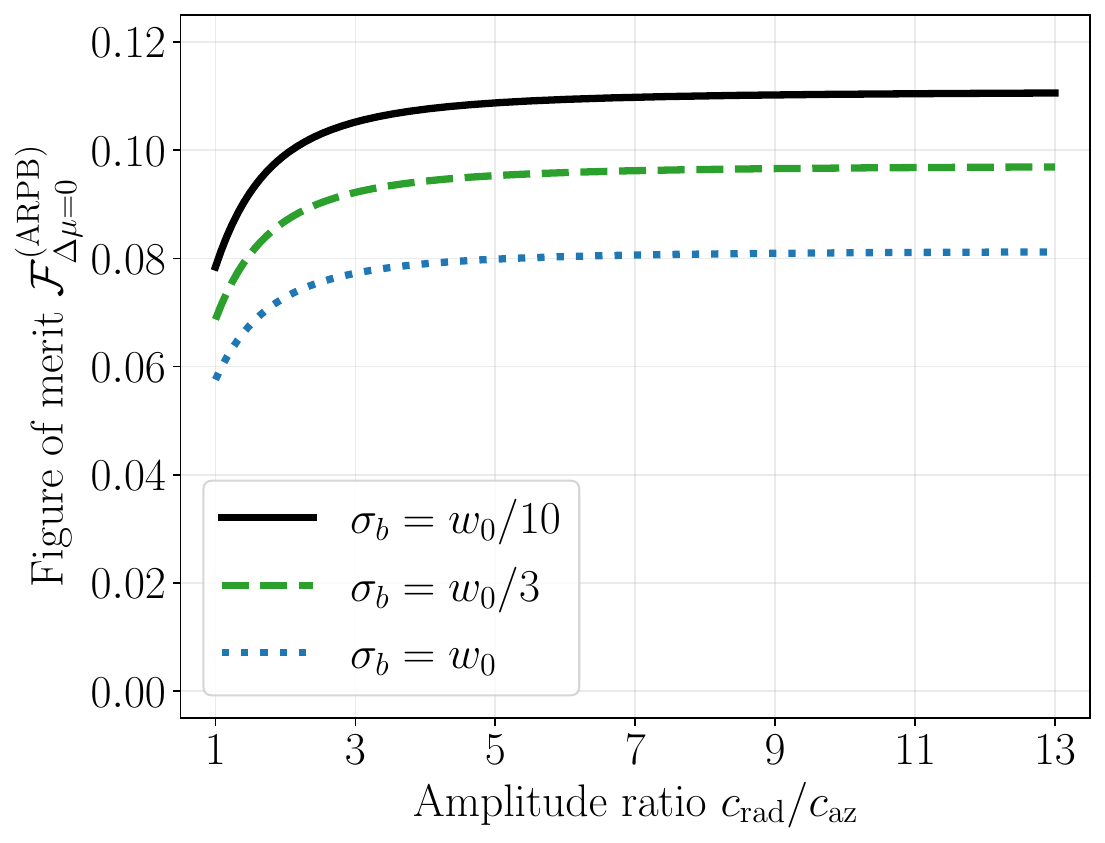}
    \caption{Same as Fig.~\ref{fig:SignalToNoise}, but for the $1s_{1/2}\to 2s_{1/2}$ transitions between Zeeman sublevels with the same magnetic quantum number, $\Delta\mu = \mu_f - \mu_i = 0$. Results are shown for three spatial widths $\sigma_b=w_0/10$, $w_0/3$, and $w_0$.}
    \label{fig:SignalToNoiseDeltaMu0}
\end{figure}

Figure~\ref{fig:SignalToNoiseDeltaMu0} displays the normalized figure of merit (\ref{eq:normalized_FOM_Mu0}) as a function of the amplitude ratio $c_{\mathrm{rad}}/c_{\mathrm{az}}$ for three different spatial widths $\sigma_b$. In contrast to the unpolarized-atom case, $\mathcal{F}^{(\mathrm{ARPB})}_{\Delta\mu=0}$ increases monotonically with the amplitude ratio and gradually approaches a finite limiting value. To understand this behavior we recall that $\mathcal{R}^{(\mathrm{ARPB})}_{\Delta\mu=0} \propto c_{\rm rad}/c_{\rm az}$, $\sqrt{\Gamma_{M1, \Delta\mu=0}^{(\mathrm{ARPB,0})}} \propto c_{\rm az}$ and, consequently, the figure of merit scales as $\mathcal{F}^{(\mathrm{ARPB})}_{\Delta\mu=0} \propto c_{\mathrm{rad}} = 1/\sqrt{1+1/(c_{\mathrm{rad}}/c_{\mathrm{az}})^2}$. For sufficiently large amplitude ratios $c_{\rm rad}/c_{\rm az} \gg 1$, while the quadratic contribution of the weak-induced $E1$ amplitude to the excitation rate remains negligible, $\mathcal{F}^{(\mathrm{ARPB})}_{\Delta\mu=0}$ approaches a value that is a factor of $\sqrt{2}$ larger than that for the equal-amplitude case, independently of the spatial width $\sigma_b$. Its actual value, however, depends on $\sigma_b$, with more tightly localized atoms yielding higher values. This dependence arises entirely from the spatially averaged $M1$ excitation rates, since the APV asymmetry parameter itself is independent of $\sigma_b$.

To estimate the upper bound on $\mathcal{F}^{(\mathrm{ARPB})}_{\Delta\mu=0}$, we consider an atom localized on the beam axis, $b=0$. In this case, the limiting value of the FOM follows directly from the field expressions~\eqref{eq:electric_magnetic_z0_approximate} and is given by $\sqrt{8}/(kw_0)\approx 0.114$ for the parameters of our present calculations. As seen from Fig.~\ref{fig:SignalToNoiseDeltaMu0}, this upper bound is nearly reached already for a spatial width $\sigma_b=w_0/10$. The relatively small value of this upper bound reflects the weakness of the longitudinal electric field compared with the transverse field of a fundamental Gaussian beam of the same optical power in the paraxial regime. Our analysis suggests, therefore, that higher values of $\mathcal{F}^{(\mathrm{ARPB})}_{\Delta\mu=0}$ may be achieved by employing more tightly focused vector light beams, for which the relative contribution of the longitudinal fields becomes more pronounced.

\section{Summary and outlook}
\label{sec:conclusion}

In the present work, we have theoretically investigated the prospects of using vector light beams for atomic parity-violation spectroscopy. To illustrate the proposed approach in a simplified scenario, we have focused on the $1s_{1/2} \to 2s_{1/2}$ photoexcitation of hydrogen-like atoms by a coherent superposition of radially and azimuthally polarized beams. In this scheme, the interference between the parity-conserving $M1$ and weak-induced $E1$ transition amplitudes can be probed by varying the relative phase $\Phi$ between the two beam components. Moreover, we have shown that the relative contribution of the $E1$–$M1$ interference to the photoexcitation rate can be substantially enhanced by adjusting the component amplitudes $c_{\mathrm{rad}}$ and $c_{\mathrm{az}}$ of the resulting azimuthally-radially polarized beam (ARPB). This enhancement exploits the distinct electromagnetic field structures associated with radial and azimuthal polarization. In particular, while the longitudinal electric field originates exclusively from the radial mode, the longitudinal magnetic field is generated by the azimuthal mode.

To better assess the potential of ARPBs for atomic parity-violation spectroscopy, we have considered in detail two photoexcitation scenarios. The first concerns the $1s_{1/2} + \gamma \to 2s_{1/2}$ transition, in which the initial state is unpolarized and the final--state magnetic-sublevel population remains unobserved. Although this scenario allows a remarkable enhancement of the relative $E1$–$M1$ interference contribution at large amplitude ratios $c_{\mathrm{rad}}/c_{\mathrm{az}}$, achieving such an enhancement requires tight localization of the target atom near the ARPB axis. This obstacle can be overcome by selectively addressing transitions between Zeeman-resolved sublevels with $\Delta\mu=\mu_f-\mu_i=0$. In this second scenario, the $E1$ and $M1$ channels are driven \textit{exclusively} by the longitudinal electric field of the radial mode $E_z^{\rm (rad)}$ and the longitudinal magnetic field of the azimuthal mode $B_z^{\rm (az)}$, respectively. Since these fields have the same spatial dependence, the relative $E1$–$M1$ interference contribution becomes independent of the transverse position of the target atom, thus offering promising opportunities for APV spectroscopy with spatially delocalized targets.

Based on our calculations we argue that the relative $E1$–$M1$ interference contribution can be substantially enhanced by using ARPBs compared with conventional plane-wave (or fundamental Gaussian) light. Such an enhancement, however, does not necessarily translate into improved statistical sensitivity, since the accompanying reduction of the parity-conserving $M1$ excitation rate may lead to a smaller shot-noise-limited figure of merit at equal optical power. The resulting loss of counting statistics can be compensated by increasing the optical power of the ARPB or by employing an \textit{ensemble} of target atoms rather than a single atom. The latter approach is particularly promising for Zeeman-resolved transitions with $\Delta\mu=0$, for which the relative APV interference contribution is independent of the transverse position of the atoms. An experimental implementation of the proposed scheme will also require careful consideration of possible off-resonant $E1$ excitation of neighboring atomic levels, in particular those responsible for the weak-interaction-induced parity mixing. 
These experimental aspects, together with the application of our approach to more experimentally relevant atomic transitions involving parity-conserving $M1$ and weak-induced $E1$ channels, 
will be explored in a forthcoming publication.

\begin{acknowledgments}
This work was funded by the Deutsche Forschungsgemeinschaft (DFG, German Research Foundation) under Project-ID 445408588 (SU 658/5-2) and Project-ID 274200144, under SFB 1227 within project B02, and under Germany’s Excellence Strategy, EXC-2123/2 QuantumFrontiers, Project No. 390837967. R.~P.~S., D.~B., and A.~S. acknowledge financial support through the QuantERA II Programme, with funding received via the EU H2020 research and innovation programme under Grant No. 101017733 and associated support from EPSRC under Grant No. EP/Z000513/1 (V-MAG). D.~B. is also supported by the Cluster of Excellence ``Precision Physics, Fundamental Interactions, and Structure of Matter'' (PRISMA++ EXC 2118/2) funded by the German Research Foundation (DFG) within the German Excellence Strategy (Project ID 390831469). J.~R. acknowledges support from a postdoc fellowship of the German Academic Exchange Service (DAAD). A.~A. was supported by the US ARO Award W911NF-23-1-0085. We are grateful for fruitful discussions with M.~Naise.
\end{acknowledgments}

\section*{Data Availability}

All numerical results presented in this study can be reproduced using the analytical expressions and parameters provided in the article. The computer codes used to obtain these results are available from the corresponding author upon reasonable request.

\appendix

%
%
\section{\label{app:electromagnetic_fields}Electromagnetic fields of radially and azimuthally polarized beams}

In order to calculate the electric and magnetic field components of radially and azimuthally polarized beams, we start with Eqs.~(\ref{eq:LG_beam_A})--(\ref{eq:A_rad_az_LG}) and expand the polarization vector $\bm{e}_{\bm{k}\lambda}$ in terms of the spherical unit vectors:
\begin{equation}
    \bm{e}_{\bm{k}\lambda} = - \lambda \sum_{m_s=-1}^{+1} D^1_{m_s \, \lambda}(\phi_k,\theta_k,0)
    \, \bm{\eta}_{m_s} \, ,
\end{equation}
where $\bm{\eta}_0 = \bm{e}_z$ and $\bm{\eta}_{\pm 1} = \mp (\bm{e}_x \pm i \bm{e}_y)/\sqrt{2}$.
The Wigner $D$-functions $D^1_{m_s \, \lambda}(\phi_k,\theta_k,0) = e^{-i m_s \phi_k} \, d^1_{m_s \, \lambda}(\theta_k)$ describe the rotation from the beam axis to the direction of the wave vector $\bm{k}$, specified by the angles $\theta_k$ and $\phi_k$. The corresponding Wigner $d$-functions
$d^1_{m_s \, \lambda}(\theta_k)$ can be expressed in terms of $\sin{\theta_k} = k_\perp / k$ and
$\cos{\theta_k} = \sqrt{k^2 - k_\perp^2} / k$.

By inserting the decomposition of the polarization vector into Eq.~(\ref{eq:LG_beam_A}) and performing the integration over the azimuthal angle $\phi_k$, we obtain the following expressions for the electric and magnetic field components without invoking the paraxial approximation:
\begin{subequations}
\label{eq:electric_magnetic_A}
\begin{align}
 E^{(\mathrm{rad})}_{r_\perp} (\bm{r}) &= -c \, B^{(\mathrm{az})}_{r_\perp} (\bm{r})
    \nonumber \\
    &= -c A_0 \int_0^{\infty}
    k_\perp \, \sqrt{k^2 - k_\perp^2} \, a_{0 \, -\lambda \,\lambda}(k_\perp) \,
    J_1 (k_\perp r_\perp) \, e^{i \sqrt{k^2 - k_\perp^2} z} \,
    \frac{d k_\perp}{2 \pi} \, , \, \\[0.3cm]
    E^{(\mathrm{az})}_{\phi_r} (\bm{r}) &= c \, B^{(\mathrm{rad})}_{\phi_r} (\bm{r})
    \nonumber \\
    &= -\omega A_0 \int_0^{\infty} k_\perp \,
    a_{0 \, -\lambda \,\lambda}(k_\perp) \, J_1 (k_\perp r_\perp) \,
    e^{i \sqrt{k^2 - k_\perp^2} z} \,
    \frac{d k_\perp}{2 \pi} \, , \, \\[0.3cm]
    E^{(\mathrm{rad})}_z (\bm{r}) &= -c \, B^{(\mathrm{az})}_z (\bm{r})
    \nonumber \\
    &= -i c A_0 \int_0^{\infty} k_\perp^2 \,
    a_{0 \, -\lambda \,\lambda}(k_\perp) \, J_0 (k_\perp r_\perp) \,
    e^{i \sqrt{k^2 - k_\perp^2} z} \, \frac{d k_\perp}{2 \pi} \, ,
\end{align}
\end{subequations}
where $J_n$ denotes the Bessel function of the first kind. All other electric and magnetic field components of the beams defined in Eq.~\eqref{eq:A_rad_az_LG} vanish. Note that, in order to retain the complete Laguerre--Gaussian momentum distribution, the integration over $k_\perp$ extends to infinity, thus accounting for both propagating ($k_\perp \leq k$) and evanescent ($k_\perp > k$) contributions to the electromagnetic fields. For the latter contributions, the Wigner $d$-functions are understood in terms of their analytic continuation, with the square root taken as $\sqrt{k^2 - k_\perp^2} = i \sqrt{k_\perp^2 - k^2}$. For the beam parameters considered in the present work, however, the evanescent contributions to the electromagnetic fields in the waist plane are negligibly small owing to the Gaussian suppression of the angular spectrum.

As can be seen from Eqs.~\eqref{eq:electric_magnetic_A}, the cylindrical components of the electric and magnetic fields depend on the radial distance $r_\perp$ from the beam axis and the longitudinal coordinate $z$, but not on the azimuthal angle $\phi_r$. This property plays an important role in our analysis of the photoexcitation of atoms by structured light.

%
%
\section{\label{app:matrix_elements}Dipole transition amplitudes for vector light beams}

The transition matrix element~\eqref{eq:transition_matrix_element} for the vector potential~\eqref{eq:LG_beam_A} with the LG angular spectrum~\eqref{eq:LG_spectrum} can be expressed in terms of the matrix elements for the absorption of plane-wave photons as
\begin{equation}
    \mathcal{M}^{({\rm LG}, 0)}_{\mu_f \mu_i}({\bm b})
    = A_0 \int a_{0 \, -\lambda \,\lambda}(k_\perp) \,
    e^{-i\bm{k}\cdot\bm{b}} \,
    \mem{n_f \kappa_f \mu_f}
        {\bm{\alpha} \cdot \bm{e}_{\bm{k}\lambda}
        \, e^{i\bm{k}\cdot\bm{r}}}
        {n_i \kappa_i \mu_i} \,
    \frac{d^2\bm{k}_\perp}{(2\pi)^2} \, ,
    \label{eq:matrix_element_A}
\end{equation}
where the exponential factor $e^{-i\bm{k}\cdot\bm{b}}$ accounts for the transverse displacement of the beam axis relative to the target atom~\cite{PeshkovPRA2017,PeshkovPRA2023}. In order to evaluate these matrix elements, it is convenient to expand the vector potential of a plane-wave component in terms of electric and magnetic multipole fields:
\begin{equation}
    \bm{e}_{\bm{k}\lambda} \, e^{i\bm{k}\cdot\bm{r}} = \sqrt{2\pi}
    \sum_{L M \mathbb{p}} i^L \sqrt{2L+1} \, (i\lambda)^\mathbb{p} \, D^L_{M \, \lambda}(\phi_k,\theta_k,0) \,
    \bm{a}^{(\mathbb{p})}_{LM}(\bm{r}) \, ,
    \label{eq:multipole_expansion}
\end{equation}
where $L$ and $M$ denote the angular momentum and its projection, while $\mathbb{p}=0$ and $\mathbb{p}=1$ refer to magnetic and electric multipole fields, respectively \cite{Rose1957}.

Making use of the multipole expansion (\ref{eq:multipole_expansion}) and applying the Wigner--Eckart theorem, we can separate the angular part of the transition amplitudes from the reduced matrix elements $a_{E1}$ and $a_{M1}$. Upon integration over the azimuthal angle $\phi_k$, the $E1$ and $M1$ transition amplitudes take finally the form
\begin{subequations}
\label{eq:multipole_matrix_element}
\begin{align}
    \mathcal{M}^{({\rm LG}, 0)}_{\mu_f \mu_i}(E1; {\bm b})
    =&
    i \sqrt{\frac{6 \pi}{2 j_f + 1}} \, \langle j_i \mu_i \, 1 \Delta\mu | j_f \mu_f \rangle \,
    a_{E1} \, e^{-i \Delta\mu \phi_b}
    \notag \\
    &\times (i \lambda) \, A_0 \, (-i)^{-\Delta\mu} \int_0^{\infty}
    k_\perp \, d^1_{\Delta\mu \, \lambda}(\theta_k) \, a_{0 \, -\lambda \,\lambda}(k_\perp) \,
    J_{-\Delta\mu}(k_\perp b) \, \frac{d k_\perp}{2 \pi} \, ,
    \label{eq:multipole_E1_matrix_element}
    \\[4pt]
    \mathcal{M}^{({\rm LG},0)}_{\mu_f \mu_i}(M1; {\bm b})
    =&
    i \sqrt{\frac{6 \pi}{2 j_f + 1}} \, \langle j_i \mu_i \, 1 \Delta\mu | j_f \mu_f \rangle \,
    a_{M1} \, e^{-i \Delta\mu \phi_b}
    \notag \\
    &\times
    A_0 \, (-i)^{-\Delta\mu} \int_0^{\infty} k_\perp \, d^1_{\Delta\mu \, \lambda}(\theta_k) \,
    a_{0 \, -\lambda \,\lambda}(k_\perp) \, J_{-\Delta\mu}(k_\perp b) \, \frac{d k_\perp}{2 \pi} \, ,
    \label{eq:multipole_M1_matrix_element}
\end{align}
\end{subequations}
where, for brevity, we have introduced $\Delta\mu = \mu_f - \mu_i$.

To establish the connection between the transition amplitudes and the local electromagnetic fields,
we again express the polarization vector $\bm{e}_{\bm{k}\lambda}$ in terms of the Wigner $D$-functions, as discussed in Appendix~\ref{app:electromagnetic_fields}. Making use of the relations
$\bm{E} = i\omega\bm{A}$ and $\bm{B} = \nabla\times\bm{A}$, we can rewrite Eqs.~\eqref{eq:multipole_matrix_element} as
\begin{subequations}
\label{eq:multipole_matrix_elements_fields}
\begin{align}
    \mathcal{M}^{({\rm LG}, 0)}_{\mu_f \mu_i}(E1; {\bm b})
    &=
    -i \sqrt{\frac{6\pi}{2j_f+1}} \,
    \langle j_i \mu_i \, 1 \Delta\mu | j_f \mu_f \rangle \,
    \frac{a_{E1}}{\omega} \, E^{\Delta\mu} (-\bm{b}) \, ,
    \\
    \mathcal{M}^{({\rm LG}, 0)}_{\mu_f \mu_i}(M1; {\bm b})
    &=
    -i \sqrt{\frac{6\pi}{2j_f+1}} \,
    \langle j_i \mu_i \, 1 \Delta\mu | j_f \mu_f \rangle \,
    \frac{a_{M1}}{k} \, B^{\Delta\mu} (-\bm{b}) \, ,
\end{align}
\end{subequations}
where $E^{\Delta\mu}$ and $B^{\Delta\mu}$ are the spherical components of the electric and magnetic fields, respectively, defined as $E^{\Delta\mu} = \bm{\eta}_{\Delta\mu}^* \cdot \bm{E}$ and $B^{\Delta\mu} = \bm{\eta}_{\Delta\mu}^* \cdot \bm{B}$. The electric and magnetic fields are evaluated at $-\bm{b}$, i.e., at the location of the target atom.

For the cylindrically symmetric beams considered in the present work, the spherical components of the electric field can be expressed in terms of the cylindrical ones as
\begin{subequations}
\label{eq:spherical_cylindrical_fields}
\begin{align}
    E^{\pm 1}(-\bm{b})
    &=
    \pm \frac{e^{\mp i\phi_b}}{\sqrt{2}}
    \left[
        E_{r_\perp}(b) \mp i E_{\phi_r}(b)
    \right] \, ,
    \\
    E^0(-\bm{b})
    &= E_z(b) \, ,
\end{align}
\end{subequations}
where the cylindrical field components are evaluated at $r_\perp=b$ and $z=0$. Analogous relations hold for the components of the magnetic field. By employing these relations in Eqs.~\eqref{eq:multipole_matrix_elements_fields} and combining $\mathcal{M}^{({\rm LG}, 0)}_{\mu_f \mu_i}(E1; {\bm b})$ and $\mathcal{M}^{({\rm LG}, 0)}_{\mu_f \mu_i}(M1; {\bm b})$ according to Eqs.~\eqref{eq:A_rad_az_LG}, we obtain the $E1$ and $M1$ transition amplitudes for azimuthally and radially polarized beams, given by Eqs.~\eqref{eq:matrix_elements_az} and~\eqref{eq:matrix_elements_rad}, respectively.

\bibliography{main}

\end{document}